\documentclass[fleqn,usenatbib]{mnras}

\usepackage{newtxtext,newtxmath}

\usepackage[T1]{fontenc}

\DeclareRobustCommand{\VAN}[3]{#2}
\let\VANthebibliography\thebibliography
\def\thebibliography{\DeclareRobustCommand{\VAN}[3]{##3}\VANthebibliography}

\usepackage{graphicx}	
\usepackage{amsmath}	
\usepackage{orcidlink}
\usepackage{multirow}

\title[Quasar and SMBH binary lightcurve simulations]{Realistic Lightcurves and Observability of Quasars and Supermassive Black Hole Binaries in LSST}

\author[Davies et al.]{
Edyn Davies\orcidlink{0009-0004-5726-1647},$^{1}$
Maria Charisi\orcidlink{0000-0003-3579-2522},$^{1,2}$
Daniel J. D'Orazio\orcidlink{0000-0002-1271-6247},$^{3,4}$
Christopher Tiede\orcidlink{0000-0002-3820-2404},$^{5}$
Ilsang Yoon\orcidlink{0000-0001-9163-0064},$^{6,7}$
\newauthor
Weixiang Yu\orcidlink{0000-0003-1262-2897},$^{8,9}$
Jessie Runnoe\orcidlink{0000-0001-8557-2822},$^{10,11}$
Andjelka B. Kova\v cevi\'c\orcidlink{0000-0001-5139-1978},$^{12}$
Dragana Ili\'c\orcidlink{0000-0002-1134-4015},$^{12,13}$
Luka \v C. Popovi\'c\orcidlink{0000-0003-2398-7664},$^{12}$
\newauthor
Sa\v sa Simi\'c\orcidlink{0000-0001-7453-2016},$^{14}$
Lorenzo Bertassi\orcidlink{0009-0009-0220-3702},$^{15,16,17}$
Megan C. Davis\orcidlink{0000-0001-9776-9227},$^{2,18}$
Marta Fatovic\orcidlink{0000-0003-1911-4326},$^{19,20,21}$
Alister W. Graham\orcidlink{0000-0002-6496-9414},$^{22}$
\newauthor
Lorena Hernandez-Garcia\orcidlink{0000-0002-8606-6961},$^{23,24}$
Dieu D. Nguyen\orcidlink{0000-0002-5678-1008},$^{25}$
Marcin Marculewicz\orcidlink{0000-0002-1380-1785},$^{26}$
Swayamtrupta Panda\orcidlink{0000-0002-5854-7426},$^{27}$
\newauthor
Claudio Ricci\orcidlink{0000-0001-5231-2645},$^{28,29,30}$
Fabio Rigamonti\orcidlink{0000-0001-7880-8825},$^{15,16,31}$
Magdalena Siwek\orcidlink{0000-0002-1530-9778},$^{32,33}$
Beatrice Sala\orcidlink{0009-0001-6791-8516},$^{15,16,34}$
\newauthor
Amy Secunda\orcidlink{0000-0002-1174-2873},$^{35}$
Francesco Tombesi\orcidlink{0000-0002-6562-8654},$^{36,37,38}$
Fan Zou\orcidlink{0000-0002-4436-6923},$^{25}$
\\
\newauthor
\emph{Affiliations are listed at the end of the paper}
}

 \date{Accepted XXX. Received YYY; in original form ZZZ}

\pubyear{\the\year{}}

\begin{document}
\label{firstpage}
\pagerange{\pageref{firstpage}--\pageref{lastpage}}
\maketitle

\begin{abstract}
Supermassive black hole (SMBH) binaries
may be detected as quasars with periodic variability in the Legacy Survey of Space and Time (LSST). Binaries can produce a variety of bright periodic signals  due to periodic modulations in the accretion rate,  relativistic Doppler boosting, and self-lensing. We present a large suite of simulated SMBH binary lightcurves that incorporate these mechanisms for a broad range of physical and observing parameters. 
The periodic signals are injected on quasar variability, described by the Damped Random Walk (DRW) and the Damped Harmonic Oscillator (DHO) models, and parameters correlated with the quasar/binary properties. We produce six-band lightcurves with LSST-like photometric errors and observing patterns. 
We also produce a control sample of quasar variability-only lightcurves with similar DRW/DHO properties, mean magnitudes, and observing patterns.  
We explore which quasar/binary parameters produce observable lightcurves in LSST and conclude that high-mass systems ($M_{\rm tot}\gtrsim10^9M_{\odot}$) can remain observable out to redshit $\sim$5-7, whereas low-mass binaries ($M_{\rm tot}\lesssim 10^7M_{\odot}$) are restricted to redshift $\lesssim 0.5$.
We demonstrate that the $r$ and $i$ bands provide the best lightcurves for periodicity searches. Binaries are more variable than single-SMBH quasars, with lightcurve variance $\sim$35-45\% higher.
However, they produce relatively weak signals with $>50\%$ of simulations showing signal-to-noise ratios $<1$, and may be challenging to detect. Simulations with periodic accretion for high eccentricity, and high mass ratio binaries produce the strongest signals.
We provide four datasets of 600,000 lightcurves each (two with binary signals and two with quasar variability only), along with the code that generated them. These lightcurves can serve as a benchmark for quasar variability studies and quasar periodicity searches.
\end{abstract}



\section{Introduction} 
\label{sect:intro}
When galaxies merge, the supermassive black holes (SMBHs) at their centres are brought together and eventually form a binary \citep{Begelman_1980}. Systems with two actively accreting SMBHs separated by kiloparsecs (known as dual AGN) have been spatially resolved repeatedly \citep[e.g., see][for a review]{DeRosa_2019}. However, systems in their final stages, when the two SMBHs are at sub-parsec separations (known as SMBH binaries) have not yet been definitively identified (e.g., see \citealt{DorazioCharisi_2023} for a review). 

Following the merger of gas-rich galaxies, the gas sinks towards the centre of the post-merger galaxy and settles in a circumbinary disc (CBD). As the binary interacts with the surrounding gas, it induces torques that expel gas from the innermost region, carving out a cavity \citep[e.g.,][]{AL94, MacFadyen_2008, Shi+2012, Dorazio_2013}. However, the cavity is not completely devoid of gas; streams of gas from the edge of the CBD flow inwards and accrete onto the SMBHs. Some of the gas becomes bound to the individual SMBHs, forming minidiscs around each SMBH that follow the motion of the SMBHs \citep[e.g.,][]{Farris+2014, Ryan_2017}.

The above processes likely produce bright electromagnetic emission, providing promising signatures to search for SMBH binaries \citep{Bogdanovic_2022,DorazioCharisi_2023, LaiMunoz_2023}.
One such signature is to identify quasars with periodic variability modulated at the orbital period or its harmonics \citep{Haiman_2009}. There are three primary mechanisms that can produce periodicity, which we briefly summarise below:

\textbf{(1) Periodic modulation of the accretion rate}: The mass accretion rate onto the SMBHs may be periodically modulated with properties that depend on the mass ratio, eccentricity, and whether the binary orbit is prograde or retrograde with respect to the CBD. For prograde circular binaries of low mass ratio, the prominent periodicity coincides with the orbital period \citep{Farris+2014, Siwek_2023}, while for higher mass ratios, it is observed at $\sim$5 times the orbital period, i.e. at the orbital period of a lump formed at the edge of the CBD \citep{MacFadyen_2008, Shi+2012, Dorazio_2013}. In the latter case, the periodicity has a sawtooth shape \citep[e.g., ][]{Duffell+2020}. For eccentric binaries, the main periodicity is expected at the orbital period, and the signal profiles may be more ``bursty'' \citep{Zrake_2021, Siwek_2023, binlite_paper}.
For retrograde binaries, a similar behavior is observed for equal mass binaries with eccentricity less than $\sim 0.55$, whereas for more eccentric systems, the main periodic component is $\sim$ 2 times the orbital period due to excitation of a disc mode \citep{Tiede_2024, binlite_paper, ONeill_2025}.
Periodic modulations of the binary emission can also arise from mutual perturbations of the minidiscs, especially in unequal-mass, eccentric systems \citep{Popovic_2021}.

\textbf{(2) Relativistic Doppler boost}: The minidiscs bound to each SMBH move at relativistic bulk orbital speeds, reaching up to ten percent the speed of light \citep{Charisi_2018, Charisi_2022}. This inevitably leads to relativistic effects, like Doppler boosting, as the SMBHs move towards and away from the observer \citep{Dorazio_2015, Xin_2020b}.
The brightness of the minidiscs appears to rise and fall periodically, even if the luminosity is constant in their rest-frame. 
The signal shape depends on the binary mass ratio and eccentricity \citep{Hu_2020} and is more prominent in unequal mass binaries that are oriented close to edge-on. Typically, it is dominated by the secondary minidisc, which accretes at a higher rate and moves faster. Circular binaries produce sinusoidal signals, with diminishing amplitudes as they approach equal mass, and the contribution of the two SMBHs cancel each other out, whereas eccentric binaries can produce a variety of periodic signals \citep{binlite_paper}.

\textbf{(3) Gravitational self-lensing}: The emission of minidiscs may also experience gravitational lensing from the companion SMBH, especially in systems close to edge-on. As one SMBH passes in front of the other, it will act as a lens, redirecting emission from the minidisc of its companion towards the observer. This produces a sharp flare in the observed brightness, which repeats periodically. Because each minidisc is lensed once per orbit, we expect two flares per period, the properties of which depend on the binary parameters \citep{DorazioDiStefano_2018, Hu_2020, Kelley_2021, Davelaar_2022, binlite_paper}. Highly inclined, eccentric binaries produce the strongest flares. The relative amplitude of the two flares scales with the mass ratio, with equal-mass binaries producing two flares of similar amplitude and unequal-mass binaries showing a much stronger flare when the secondary minidisc is lensed.

With these mechanisms in play, we expect SMBH binaries to produce a variety of periodic signals. This motivated large systematic searches for quasar periodicity,
which identified $>$200 binary candidates.
Searches were carried out across the electromagnetic spectrum, e.g., in optical \citep{Graham_2015b,Charisi_2016,Liu_2019,Chen_2020, Fatovic_2023, Chen_2024, Huijse_2025}, infrared  \citep{Luo_2025}, X-rays \citep{Serafinelli_2018a,Serafinelli_2020, Liu_2020}, radio \citep{Molina_2026}, and gamma-rays \citep{Sandrinelli2018}.

However, it is difficult to confirm these candidates because AGNs are intrinsically variable. This variability is typically modelled as a damped random walk (DRW; \citealt{kbs, MacLeod_2010, Kozlowski_2010, Suberlak_2021}), but recent work has also employed a damped harmonic oscillator (DHO; \citealt{eztao_paper, new_eztao_paper}). 
The stochastic variability of quasars can closely mimic periodicity, introducing false positives \citep{Vaughan_2016, Witt_2022, Robnik_2024, Davis_2024}. This is exacerbated by the irregular sampling of the lightcurves and the limited baselines (in comparison to the relatively long binary periods), which do not allow us to capture multiple cycles of periodicity. Multi-wavelength follow ups can provide additional evidence for the candidates, but the typically low-quality data make it difficult to discern between stochastic variability and each respective signature \citep{Dorazio_2015, Charisi_2018, Xin_2020a, Xin_2020b,Thrane_2020}.

The stochastic noise of quasars (and the tools we employ) can also limit our ability to detect genuine periodicity. 
For instance, previous searches for SMBH binaries have primarily focused on sinusoidal periodicity, and may have missed many binaries with more complex signals. \cite{Lin_2026} recently demonstrated that the Lomb-Scargle periodogram recovers only $\sim1\%$ of sawtooth-shaped signals. This is also due to the presence of red noise, since even for sinusoids (for which it is optimised), only $\sim23\%$ of the injected signals are recovered. \cite{Bertassi_2026} proposed a solution expanding on models using Gaussian processes \citep{Rigamonti2025} and employing a flexible periodic kernel. This more-sensitive algorithm can detect $\sim50 \%$ of the sinusoidal and $\sim65 \%$  of the sawtooth-shaped signals from \cite{Lin_2026}. However, this method is computationally expensive and efficiency improvements are required for analyzing massive datasets.  \cite{Park_2026} also showed that the Lomb-Scargle periodogram fails to detect self-lensing flares, but matched-filtering can offer a promising alternative. Finally, wavelet-based methods may also be able to detect non-sinusoidal periodicity \citep{Banaszak2026, QhX}.

The above demonstrate the challenges we will face with periodicity searches with the Legacy Survey of Space and Time (LSST) of the Rubin Observatory.
LSST will survey the sky over a 10-year baseline, taking multi-wavelength observations of billions of sources \citep{Ivezic_2019}. With 20-100 million quasars (at least three orders of magnitude more sources than previous surveys), LSST is expected to detect hundreds to thousands of candidates \citep{Xin_2021,Kelley_2021,Cocchiararo2024,Park2025,Chiesa_2026}. The high-quality observations and the possibility of observing tens or even hundreds of cycles can lead to candidates that could be confidently distinguished from intrinsic quasar variability with high reliability \citep{Witt_2022, Davis_2024,Bertassi_2026b}. 
Quasar lightcurves obtained with the LSST commissioning camera are already available through
the first data preview (DP1), with a small sample presented in  \citet{Kovacevic_2026}. 

Here we perform a large suite of simulations with a variety of realistic binary signals using \texttt{binlite} \citep{binlite_code}. The signals are derived from combinations of the three periodic models listed above for a wide range of binary parameters. We also include realistic quasar noise using \texttt{EzTao} \citep{eztao_code}, employing both the DRW and the DHO models. 
Finally, we use \texttt{rubin\_sim} \citep{rubinsim_code} to apply realistic photometric errors and sample the lightcurves with cadences as expected for the Wide Fast Deep (WFD) and Deep Drilling Field (DDF) survey modes of LSST. We use these simulations to delineate the parameter space for which binaries will produce observable lightcurves in LSST and assess their quality. 
These datasets will be made publicly available on Zenodo \citep{dataset_zenodo} for the community to test periodicity detection algorithms.
In addition to the binary simulations, we simulate a control sample of lightcurves that include quasar variability-only, which can be used to establish the rate of false detections and also for general quasar variability studies. We provide the following four sets of simulations, each containing 600,000 lightcurves with:
\\ (A) DRW + periodic binary signals (\texttt{drw+p}),\\ (B) DRW  only (\texttt{drw}), \\(C) DHO + periodic binary signals (\texttt{dho+p}), and\\ (D) DHO only (\texttt{dho}). 

In Section \ref{sect:methods}, we describe the simulation framework. In Section \ref{sect:results}, we present the results regarding observability and the properties of our simulations. We discuss caveats and implications of our work in Section \ref{sect:discussion}, and in Section \ref{sect:conclusion}, we summarise the findings and conclusions of this study.
We assume a flat lambda cold dark matter ($\Lambda$CDM) cosmology with $H_0 = 67.4$ km/s/Mpc and $\Omega_m = 0.315$ \citep{Planck_2018}.

\section{Methods} \label{sect:methods}
Here we describe the steps we follow to obtain realistic LSST-like simulations of binary signals with quasar noise and a control sample of lightcurves with quasar variability-only. We describe the binary signal simulations in Section \ref{sect:signals}, the simulations of quasar noise in Section \ref{sect:quasar noise}, the LSST photometric errors and lightcurve sampling in Section \ref{sect:rubinsim}, and the simulated parameter space in Section \ref{sect:simulated datasets}.

\subsection{SMBH Binary Signals} \label{sect:signals}
We simulate binary signals using the public software package \texttt{binlite} \citep{binlite_code}. This package uses the binary parameters as inputs, and it models the Doppler boosting, self-lensing, and accretion modulation signals for equal-mass binaries and a variety of eccentricities ($e<0.9$, though we restrict our simulations to $e<0.7$, see Section \ref{sect:simulated datasets}). 
Since \texttt{binlite} only provides the accretion modulation signal and the aggregated relativistic Doppler boosting and self-lensing signal, we isolate the three distinct models. We note that \texttt{binlite} provides realistic signals, but one of our goals is to provide
a dataset with the widest representation of possibilities. This will allow us to test periodicity detection algorithms, some of which may be tailored to specific types of signals (e.g., \citealt{Park_2026}). For this, our simulations include both distinct signals and combinations of those. We also modify \texttt{binlite} to extend to unequal-mass binaries (see below).

\texttt{binlite} simulates the flux from a binary system as the sum of three disc components: the CBD, and the minidiscs of the primary and secondary SMBHs. The average flux of each disc is calculated as the composite blackbody emission from an optically thick alpha disc with a radially-dependent temperature profile $T_j(r) \propto \left(M_j \dot{M}_j / r^3 \right)^{1/4}$, where $M_j$ and $\dot{M}_j$ are the central mass and accretion rate of the respective disc, and $r$ is the radial distance from the centre of the disc. We calculate the accretion rate of the CBD, $\dot{M}_{\rm CBD}$, from the Eddington rate for the total mass, drawing values for the Eddington fraction $f_{\rm Edd}$. For the minidiscs, we 
use a preferential accretion factor, $\lambda(q,e)$, to calculate $\dot{M}_1$ and $\dot{M}_2$ in terms of $\dot{M}_{\rm CBD}$, as described below. The minidiscs are modelled with an inner radius equal to the SMBH's inner-most stable circular orbit (ISCO) and an outer radius of the tidal truncation radius, which depends on the mass ratio and binary semi-major axis, $a$. The CBD extends from $2a$ to $100a$ \citep[see ][for details]{binlite_paper}.
The accretion modulation signal is obtained from two-dimensional (2D) hydrodynamical simulations in \cite{DOrazio_2021} and \cite{Tiede_2024}, while the Doppler boosting and self-lensing signals are calculated analytically.

We include the accretion modulation for unequal-mass binaries by incorporating into \texttt{binlite} accretion time series from \cite{Siwek_2023}\footnote{We note that while a majority of these accretion simulations are from \cite{Siwek_2023}, we also include some of the newer simulations presented in \cite{Siwek_2026} to expand our coverage of the parameter space.}. These evolve the binary for 2000 orbits at fixed values of mass ratio $q$ and eccentricity $e$, while the simulations in \texttt{binlite} evolve the eccentricity continuously from $e=0$ to $e=0.9$ over 20,000 orbits \citep{binlite_paper}.\footnote{\texttt{binlite} provides simulations for both prograde and retrograde binary orbits, but we focus only on prograde orbits since simulations for unequal-mass retrograde binaries are not available.}
In its original implementation, \texttt{binlite} obtains a fixed accretion template for each eccentricity by passing a Gaussian window (with standard deviation of 20 orbits) centred at the input eccentricity over the entire accretion time series. Then it constructs a Fourier series for the accretion rates, $\dot{M}_j(t)$, using the binary orbit as the fundamental frequency (see eq. 2 and 3 in \citealt{binlite_paper}). The flux of each disc is modulated by a factor of $\dot{M}_j(t) / \left\langle \dot{M}_{j}(t) \right \rangle$, where $\dot{M}_j(t)$ and $\left\langle \dot{M}_{j}(t) \right \rangle$ are the accretion rate and average accretion rate, respectively, for disc $j$.

We use a similar approach to obtain periodic templates from the time series in \cite{Siwek_2023}. Since there is substantial orbit-to-orbit variability in the signal profile as the binary evolves, we randomly select a segment of the time series by centring a Gaussian window (with a standard deviation of 10 orbits) on a random point in time. We then construct a Fourier series of the accretion rate, but using double the resolution for the accretion time series (from 500 points per orbit used in \texttt{binlite} to 1000 points).
This allows us to capture the different variability patterns and generate a variety of accretion templates for each pair of $q$ and $e$. 
In simulations with $e<0.1$ and mass ratios $q \gtrsim 0.2$, the dominant periodic component is at 5$\times$ the orbital period due to the lump in the CBD \citep{binlite_paper,Siwek_2023, Siwek_2026}. In this regime, the periodic template includes five orbits, and the Fourier series is reconstructed with a fundamental frequency of one fifth the orbital frequency. Lump-dominated signals may be challenging to detect, as the main periodic component can become longer than the LSST baseline  \citep{Cocchiararo2024,Cocchiararo2025}.

The simulations from \cite{Siwek_2023} also provide the relative accretion rate to each SMBH as a function of mass ratio and eccentricity, i.e. $\lambda (q,e) = \dot{M_2}/ \dot{M_1}$. This allows us to extend the Doppler boost and self-lensing models to unequal-mass binaries. For this, we first estimate the accretion rates of the primary and secondary minidiscs as $\dot{M}_1 = \dot{M}_{\rm CBD} / \left(1+\lambda \right)$ and $\dot{M}_2 = \lambda \dot{M}_{\rm CBD} / \left(1+\lambda \right)$. Since the simulations were performed for discrete pairs of $q$ and $e$, we linearly interpolate $\lambda (q,e)$  to obtain its value for any $q$ and $e$. The accretion rates determine the radially dependent temperatures of the minidiscs, and in turn, their fluxes.

The flux of each minidisc is boosted by a factor $\mathcal{D}_j$, (with $j=1$ for the primary and $j=2$ for the secondary), which depends on its line-of-sight velocity: 
\begin{equation}
    \label{eq:vlos}
    v_{\mathrm{LOS}, \, j} = v_{\rm bary} \pm \frac{\omega_{\rm orb} \, a_j \sin(i) \left[\cos(\Omega + f) + e \cos(\Omega) \right]}{\sqrt{1-e^2}}
\end{equation}
where $v_{\rm bary}$ is the velocity of the barycentre along our line-of-sight (set to zero, as in \texttt{binlite}), $\omega_{\rm orb}$ is the binary orbital frequency ($\omega_{\rm orb} = 2\pi /P_{\rm orb}$), $a_j$ is the semi-major axis of the SMBH orbit ($a_1=a/(1+q)$, $a_2=qa/(1+q)$), $i$ is the inclination angle between the line-of-sight and the normal of the orbital plane (with $0^{\circ}$ corresponding to face-on orbits and $90^{\circ}$ edge-on), $\Omega$ is the argument of pericentre, and $f$ is the true anomaly angle (see derivation and Figure 1 in \citealt{Charisi_2022}). The orbital period $P_{\rm orb}$ in the binary rest-frame is related to the observed period $P$ through the redshift $z$ as $P_{\rm orb}=P/(1+z)$. The plus or minus sign indicates that the two SMBHs are moving in opposite directions, and, as in \texttt{binlite}, we assign the plus to the primary SMBH and the minus to the secondary. A positive (negative) line-of-sight velocity indicates that the SMBH is approaching (receding).

The Doppler magnification $\mathcal{D}_j$ is then defined as:
\begin{equation}
    \label{eq:doppler factor}
    \mathcal{D}_j = \left( \frac{\sqrt{1-\left(v_j/c\right)^2}}{1-v_{\mathrm{LOS}, \, j}/c} \right)^{3-\alpha_{\nu}}
\end{equation}
where $v_j$ is the Keplerian orbital velocity of the minidisc, $c$ is the speed of light, and $\alpha_{\nu}$ the spectral slope of the quasar spectrum (see derivation in \citealt{DorazioCharisi_2023}). 
We estimate the spectral slope from the composite quasar spectrum in \cite{VandenBerk_2001}, the continuum of which is approximated with a broken power-law with $\alpha_{\nu} = -0.46$  for rest-frame wavelength $\lambda_{\rm RF} < 5000 \textup{~\AA}$ and $\alpha_{\nu} = -1.58$ for $\lambda_{\rm RF} > 5000 \textup{~\AA}$. Since we simulate binaries with a range of redshifts, we calculate which part of the emitted spectrum falls into each LSST band by estimating whether the redshifted ``break'' of the spectrum is above or below the effective wavelength of each band and use the respective spectral index.
We note that recent work with broad-band spectra spanning from ultraviolet to near-infrared suggested that the reddening for $\lambda_{\rm RF} > 5000\textup{~\AA}$ in \cite{VandenBerk_2001} is due to host contamination \citep{Kishimoto_2008, Selsing_2016}.
However, this choice affects only the Doppler magnification factor (Equation \ref{eq:doppler factor}) and sources with redshift $<1.1$, and it should not have a significant impact on our results.

\begin{figure}
    \centering
    \includegraphics[width=1.0\linewidth]{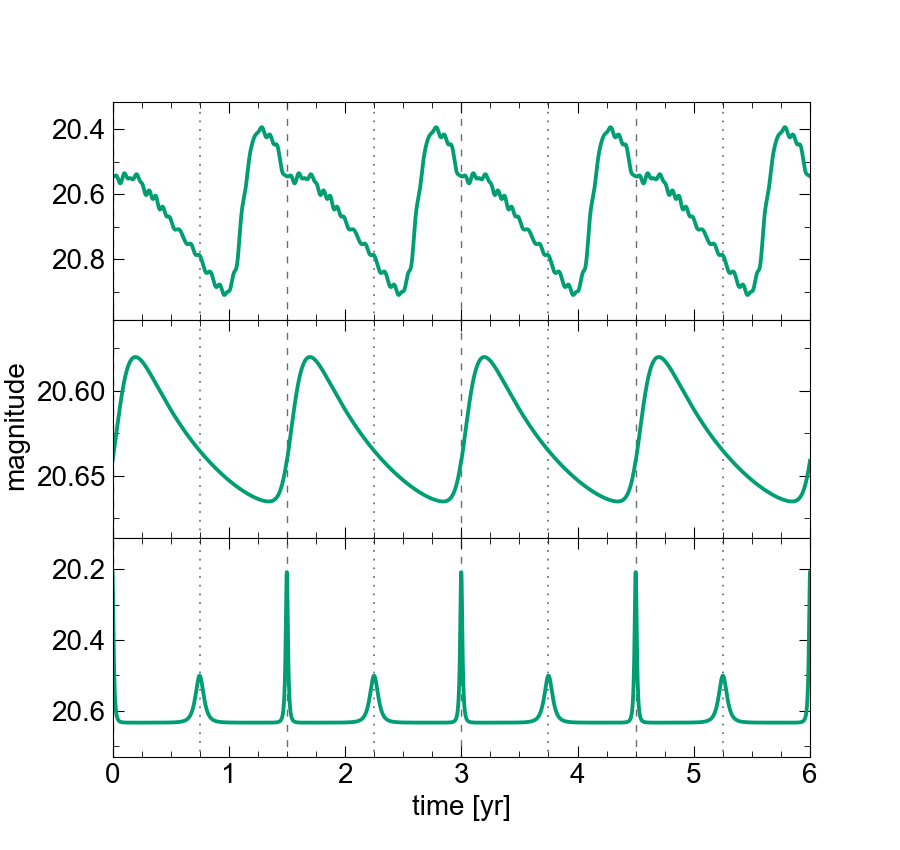}
    \caption{Lightcurves (in the $i$ band) for accretion modulation (upper panel), Doppler boosting (middle panel), and self-lensing flares (lower panel) generated using \texttt{binlite}. 
    The grey dashed lines represent when the SMBHs are at pericentre, and the grey dotted lines represent when the SMBHs are at apocentre.}  
    \label{fig:signals}
\end{figure}

Finally, the self-lensing signal is calculated using the magnification of a point source by a point mass $\mathcal{M}_j$ \citep{Paczynski_1986, DorazioDiStefano_2018}:
\begin{equation}
    \label{eq:lensing mag}
    \mathcal{M}_{j} = \frac{u^2 + 2}{u \, \sqrt{u^2 + 4}}
\end{equation}
where $u$ is the angular separation between the point source (i.e. the minidisc of the SMBH that is lensed) and the point mass (i.e., the other SMBH) in units of the Einstein radius. For each binary orbit, we expect two self-lensing flares, when each minidisc is lensed by the other SMBH.
The time between the two flares and their relative strength depends on the eccentricity, mass ratio, and orientation of the binary.

\begin{figure}
    \centering
    \includegraphics[width=1.0\linewidth]{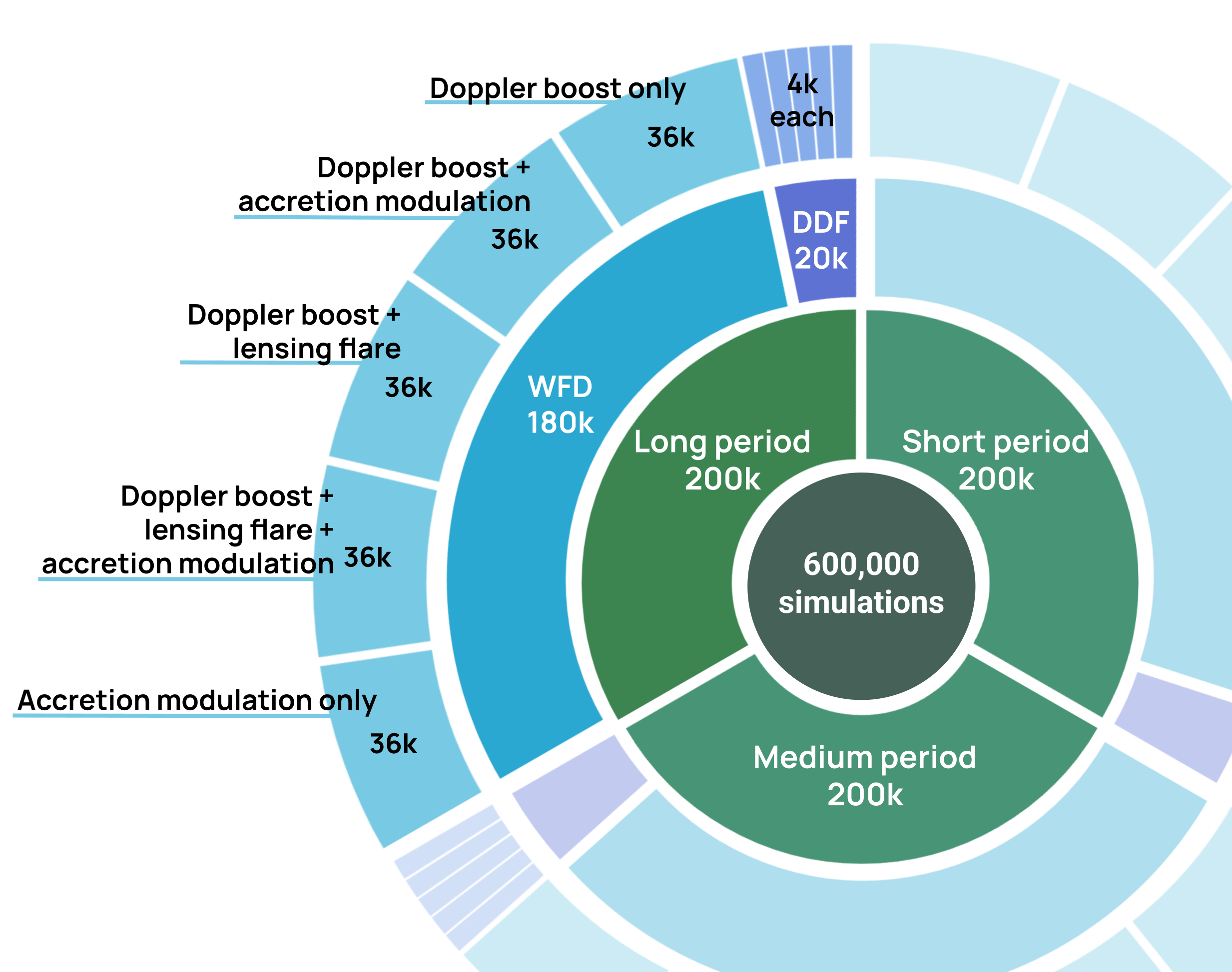}
    \caption{Breakdown of simulations in each dataset. The simulations are equally split among 3 period groups, with long periods (2-10 yrs), medium periods (0.5-2 yrs) and short periods (1 day-0.5 yr), shown in  the inner ring. 
    The ligthcurves in each period group are split between the two LSST survey modes, with 90\% simulated in the WFD and 10\% simulated in the DDFs, shown in the middle ring. The outer ring shows the 5 signal models, which are equally represented in each survey mode.}
    \label{fig:groups}
\end{figure}

In Figure \ref{fig:signals}, we show the three distinct signals produced by a binary at redshift of $z=1$, with total mass $M_{tot}=5 \times 10^8 \; M_{\odot}$, mass ratio of $q=0.4$, observed orbital period $P = 1.5 \, \mathrm{yr}$, eccentricity $e=0.4$, and Eddington ratio of $f_{\mathrm{Edd}}=0.2$.
The upper panel shows the binary signal due to accretion modulation, the middle panel shows the Doppler boosting signal, and the lower panel shows the self-lensing signal. For the latter two, the signal is also defined by geometric factors, such as the orbital inclination $i=85^{\circ}$ and the argument of pericentre $\Omega=90^{\circ}$ (corresponding to an observer located along the semi-major axis of the binary, closest to the apocentre of the secondary). Due to the chosen orientation with respect to the observer, the flares coincide with pericentre and apocentre passages. We emphasise that we isolate the self-lensing flares from the Doppler boost signal for demonstration purposes, but in reality these two signals will co-exist (see below).

Finally, the total observed flux $F_{\nu}(t)$ of the aggregate signal is the sum of the flux of the CBD  $F_{\nu,\, \mathrm{CBD}}$ and that of the minidiscs, combining accretion modulation, Doppler boosting, and self-lensing as:
\begin{equation}
    \label{eq:emitted flux}
    F_{\nu}(t) = F_{\nu,\, \mathrm{CBD}} + \sum_{j=1,\,2} \frac{F_{\nu,j} \dot{M}_j(t) \, \mathcal{D}_j(t) \, \mathcal{M}_j(t)}{\left\langle \dot{M}_{j}(t) \right \rangle},
\end{equation}
where the CBD flux is conservatively assumed to be steady \citep{binlite_paper}.
As mentioned above, in order to capture the widest variety of binary signals, we simulate five physically motivated scenarios: (1) accretion modulation only (hereafter \texttt{acc}), (2) Doppler boosting only (hereafter \texttt{db}), (3) accretion modulation + Doppler boosting (\texttt{acc+db}), (4) Doppler boosting + self-lensing flares (\texttt{db+slf}), and (5) accretion modulation + Doppler boosting + self-lensing flares (\texttt{acc+db+slf}). The simulations are equally split among those five models, with 120,000 total in each signal type sub-group, as shown in the outer layer of Figure \ref{fig:groups}.

We note that the accretion modulation signal is independent of the system's orientation, in contrast to the Doppler boosting and self-lensing signals, which are sensitive to the orbital inclination (and the brightness of the minidiscs). The Doppler boosting signal may be present, albeit weak, for systems on orbits far from edge-on, while the self-lensing signal is only present when the orbit is well aligned with our line-of-sight. For this reason, we do not simulate cases with self-lensing only, because a binary capable of producing self-lensing flares would also produce a strong Doppler boosting signal.

\subsection{Quasar variability noise} \label{sect:quasar noise}

Our simulations include quasar variability  generated using the public software package \texttt{EzTao} \citep{eztao_code}. This models the variability as a continuous-time autoregressive moving-average (CARMA) process \citep{Kelly_2014}. We generate two sets of simulations including two low-order CARMA models, namely the DRW model, i.e. a CARMA (1,0) process, and the DHO model, i.e. a CARMA (2,1) process.

The DRW provides a successful description of optical AGN lightcurves and is the most widely used model. It is described by two parameters: the characteristic damping timescale $\tau$ and the asymptotic variability amplitude $\sigma_{\rm DRW}$, which is equal to the standard deviation of the lightcurve for sufficienty long baselines (longer than several times $\tau$). This can be defined in terms of the asymptotic amplitude of the structure function $SF_{\infty}=SF(\Delta t \gg \tau)$ as $\sigma_{\rm DRW} = SF_{\infty} / \sqrt{2}$ \citep{MacLeod_2010, Kozlowski_2010}. There are several definitions of $\sigma_{\rm DRW}$ in the literature, but here we define it as in \cite{MacLeod_2010} and \cite{eztao_paper}.

Previous studies (e.g., \citealt{MacLeod_2010,Suberlak_2021, Burke_2023}) have found correlations between the quasar properties and the DRW parameters. 
We associate the DRW parameters to the binary parameters,
using the correlations from \cite{Burke_2023} (that combine the relations from \citealt{MacLeod_2010}, \citealt{Burke_2021a}, and \citealt{Suberlak_2021}), 
which have the following form:
\begin{align}
  \label{eq:drw params}
  \log_{10}f = A + B \log_{10} \left(\frac{\lambda_{\rm RF}}{4000 \textup{~\AA}} \right) + C \left(M_i + 23 \right) \notag \\ 
   +  \, D \log_{10} \left(\frac{M_{\rm BH}}{10^9 M_{\odot}} \right)
\end{align}
where $M_i$ is assumed to be the average absolute $i$ band magnitude of the binary and $M_{\rm BH}$ the mass of the central SMBH (in \citealt{Burke_2023}), here assigned to the total mass of the binary. The coefficients $A-D$ are listed in Table \ref{tab:carma coefs} for $f=SF_{\infty}, \, \tau$ in the binary rest frame. Note that these parameters must be converted to the observer frame to input into \texttt{EzTao} \citep[see e.g., ][for conversion]{MacLeod_2010}. We emphasise that these correlations were derived for typical quasars, which likely include a single SMBH, and it is unclear whether they could be applied to binary systems (see also Section \ref{sect:discussion}); however, they provide a reasonable assumption for the noise.

For each simulation, we produce lightcurves across all six LSST bands. The DRW parameters are slightly different from band to band (e.g., see Equation \ref{eq:drw params}), but we generate each six-band lightcurve with a fixed random seed to ensure a consistent DRW realization across bands \citep{eztao_code}. We note that we do not include time lags between the different bands (see Section \ref{sect:discussion}). We also emphasise that even though the seed is kept fixed for each six-band lightcurve, a different fixed seed is used in each six-band simulation.
For each binary simulation, we also produce a six-band DRW-only lightcurve using the average magnitude of the binary signal and the same DRW parameters, but we use a different realization (i.e. using a different random seed). The noise-only simulations provide the necessary control sample that allow us to test periodicity algorithms for false positives.

For the second set of simulations, we generate DHO noise because recent studies (e.g., \citealt{Moreno_2019, eztao_paper, new_eztao_paper}) suggest that this model may provide a better description of quasar variability. 
The majority of quasars are best fit by the ``overdamped'' DHO model \citep{new_eztao_paper}, which can be described by the following four parameters: the long-term decay timescale $\tau_{\rm decay}$, the standard deviation of variability $\sigma_{\rm DHO}$, the short-term perturbation timescale $\tau_{\rm pert}$, and the amplitude of short-term perturbations $\sigma_{\epsilon}$. Similar to DRW, the DHO parameters can be linked to quasar properties (which we then associate with binary properties) using the correlations from \cite{new_eztao_paper}, as follows:
\begin{align}
  \label{eq:dho params}
  \log_{10}f = A \, \log_{10} \left(\lambda_{\rm RF}\right) + B \, \log_{10} \left(f_{\rm Edd} \right)  
  \notag \\ 
   +  \; C \, \log_{10} \left(M_{\rm BH} \right) + D
\end{align}
The coefficients $A-D$ are listed in Table \ref{tab:carma coefs} for the overdamped DHO parameters ($f=\sigma_{\rm DHO}, \, \tau_{\rm decay}, \, \sigma_{\epsilon}, \, \tau_{\rm pert}$) in the binary rest frame and converted to the observer frame to input into \texttt{EzTao} \citep[see][for conversions]{eztao_paper}.
Similar to the DRW datasets, we also simulate a noise-only case for the DHO model with the same parameters as in the binary simulations, but again, we use a different random seed.
\begin{table}
    \centering
    \caption{Coefficients in Equations \protect\ref{eq:drw params} and \protect\ref{eq:dho params} from \protect\cite{Burke_2023} and \protect\cite{new_eztao_paper}, respectively.}
    \begin{tabular}{c c | c c c c}
    \hline
    \multicolumn{2}{c|}{DRW} & $A$ & $B$ & $C$ & $D$ \\
    \hline
    \multirow{2}{*}{(Eq. \ref{eq:drw params})} & $SF_{\infty}$ & -0.51 & -0.479 & 0.131 & 0.18 \\
     & $\tau$ & 2.029 & 0.17 & 0.03 & 0.38 \\
    \hline
    \hline
      \multicolumn{2}{c|}{DHO} & $A$ & $B$ & $C$ & $D$ \\
      \hline
    \multirow{4}{*}{(Eq. \ref{eq:dho params})} & $\sigma_{\rm DHO}$ & -0.746 & -0.382 & -0.270 & 3.705 \\
     & $\tau_{\rm decay}$ & 0.388 & -0.087 & -0.031 & 1.305 \\
     & $\sigma_{\epsilon}$ & -1.444 & -0.336 & 0.025 & 2.534 \\
     & $\tau_{\rm pert}$ & 0.448 & -0.376 & -0.405 & 2.180 \\
    \hline
    \end{tabular} 
    \label{tab:carma coefs}
\end{table}

\subsection{LSST simulations} \label{sect:rubinsim}

Our simulated data closely match our expectations for the LSST dataset. In particular, LSST will survey the sky using two primary observing modes: the WFD\footnote{https://survey-strategy.lsst.io/baseline/wfd.html} (including some mini-surveys\footnote{https://survey-strategy.lsst.io/baseline/minis.html}),
which covers 19,600 deg$^2$ and comprises $\sim$ 90\% of the survey time, and the DDFs, which covers five specific regions on the sky (each with a diameter of $\sim3.5^{\circ}$) and accounts for $5-10\%$ of the total observation time \citep{Ivezic_2019}. To reflect roughly the relative time spent in each survey mode, 90\% of the lightcurves have properties characteristic of the WFD mode, while the remaining 10\% have properties characteristic of the DDFs, as shown in the middle layer of Figure \ref{fig:groups}. We note that in the WFD simulations, we also include mini-surveys, like the Dusty Plane and the South Celestial Pole, while in the DDFs, we also include the outer edges of the fields, which receive denser coverage compared to WFD but are not formally considered DDFs (see Section \ref{sect:results lc quality}).

We simulate realistic LSST lightcurves using the public software package \texttt{rubin\_sim} (version 2.2.4; \citealt{rubinsim_code}), which generates observation timestamps and $5\sigma$ depths for each $ugrizy$ filter based on an input sky position. For the cadence, we select \texttt{baseline$\_$v4.3},\footnote{https://survey-strategy.lsst.io/baseline/changes.html} one of the standard cadence simulations, 
which produces lightcurves with visits consisting of two 15-second exposures that alternate between two of the $ugrizy$ filters per visit.
Over the 10 year baseline, this results in lightcurves with $\sim800$ observations across all six bands for WFD and approximately 20,000 observations for the DDFs \citep{Ivezic_2019}. 
Note that the observing strategy has recently evolved beyond \texttt{baseline$\_$v4.3} (see discussion in Section \ref{sect:discussion}).

For each WFD simulation, we randomly draw a sky position from a uniform distribution across the LSST footprint (with declinations between $-70^{\circ}$ and $7^{\circ}$), 
and for the DDFs, we randomly draw coordinates within the 5 selected fields.
Once we obtain the sampling pattern from \texttt{rubin\_sim}, we downsample the binary signals, which are generated in evenly sampled intervals every $0.001P$ (twice the standard temporal resolution used in \texttt{binlite}, and sufficient to capture short-lived features, like the self-lensing flares), using a linear interpolator to match the exact LSST timestamps. Similarly, the quasar variability time series are evenly sampled every 2 minutes (1 minute) for the WFD (DDF) simulations and are then downsampled to the LSST timestamps using \texttt{EzTao}'s built-in function \texttt{downsample\_byTime}.

\begin{figure}
    \centering
    \includegraphics[width=1.0\linewidth]{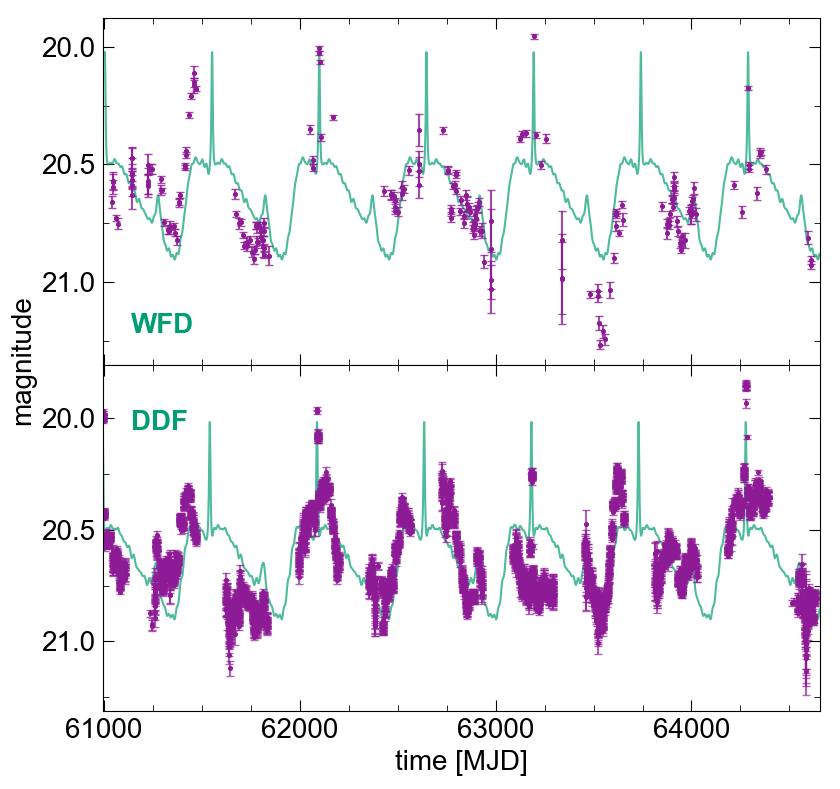}
    \caption{Example $i$ band lightcurves consisting of the aggregate signal from the three panels of Figure \protect\ref{fig:signals}, and DRW variability with observing properties characteristic for WFD (upper panel) and the DDFs (lower panel). The green curves show the injected binary signal, and the purple points represent the LSST observations (i.e., after including quasar noise and photometric errors). The error bars reflect the photometric errors.}  
    \label{fig:signals+noise+LSST}
\end{figure}

Next, we calculate the total photometric uncertainty $\sigma_1$ for each observation as
\begin{equation}
    \label{eq:photo err 1}
    \sigma_1^2 = \sigma_{\rm sys}^2 + \sigma_{\rm rand}^2
\end{equation}
where $\sigma_{\rm sys}$ is the systematic photometric error (e.g., due to imperfect modelling of the point spread function), which we set to $\sigma_{\rm sys}=0.005$ mag \citep{Ivezic_2019}, and $\sigma_{\rm rand}$ describes the random photometric error, which depends on the $5\sigma$ depth, $m_5$ \citep{Sesar_2007}:
\begin{equation}
    \label{eq:photo err 2}
    \sigma_{\rm rand}^2 = \left(0.04 - \gamma \right)x + \gamma x^2
\end{equation}
where $\gamma$ is a band-dependent parameter (e.g., see Table 2 in \citealt{Ivezic_2019} 
), $x = 10^{0.4\left(m - m_5 \right)}$, and $m$ is the magnitude of the source. 
For each observation, we calculate the random photometric error $\sigma_{\rm rand}$ based on the combined magnitude $m$ of the binary signal and quasar noise (or the magnitude $m$ of the quasar variability for the noise-only samples) of each data point and the respective depth $m_5$ generated by \texttt{rubin\_sim}. 

The photometric errors become increasingly non-Gaussian in magnitude space for sources close to the 5$\sigma$ depth, and thus we add them to the lightcurves after converting them to flux. 
Specifically, first, we convert the magnitudes $m$ of each data point to flux $F$. Then, the photometric errors, $\sigma_{1}$, which are calculated in magnitudes from Equation \ref{eq:photo err 1} are converted to flux space, $\sigma_{1, \rm flux}$. For this, we use the second order Taylor expansion of the measured magnitude about the true magnitude, and we solve for the uncertainty in flux:
\begin{equation}
    \label{eq:photo err flux2}
    \sigma_{1, \rm flux} \simeq \left(2 F^2 \frac{\sqrt{C^2 + 3 {\sigma_{1}^2}} -C}{3C}\right)^{1/2}
\end{equation}
where $C=2.5/\mathrm{ln}(10)$ is a constant.
We then draw from a Gaussian distribution with zero mean and standard deviation of $\sigma_{1, \rm flux}$ and add the photometric errors to the lightcurves in flux before converting them back to magnitudes.

Figure \ref{fig:signals+noise+LSST} shows example lightcurves with a 10-year baseline consisting of the aggregate signal of the three components in Figure \ref{fig:signals} and a DRW realization, with a sampling pattern characteristic of the WFD (upper panel) and the DDFs (lower panel)
in the $i$ band. The WFD lightcurve has 200 observations, while the DDF lightcurve is significantly more densely-sampled with $>$5000 observations.
These examples are typical for the $i$ band, which provides some of the highest quality lightcurves in terms of cadence and photometric errors. 


\subsection{Simulated Datasets} \label{sect:simulated datasets}
The binary signals and the resulting lightcurves are determined by randomly drawing 
the following 7 parameters: (1) total mass, $M_{\rm tot}$, (2) mass ratio, $q=M_2/M_1$, (3) the redshifted orbital period, $P$
(which typically coincides with the observed periodicity),\footnote{For binaries with $e\lesssim0.1$ and $q\gtrsim 0.2$, the dominant periodicity in the accretion-modulation signal coincides with the period of the lump in the CBD at $\sim$5 times the orbital period. The main periodic component may be longer than the LSST baseline and thus  unobservable for a range of orbital period (e.g., see \citealt{Cocchiararo2024}, and \citealt{Cocchiararo2025}).} (4) eccentricity, $e$, (5) inclination angle, $i$, 
(6) argument of pericentre, $\Omega$, and (7) redshift, $z$. The binary signal also depends on the Eddington fraction $f_{\rm Edd}$, which is determined by the total binary mass (as described below) and, in the case of Doppler boosting, on the spectral index, $\alpha_{\nu}$, which is determined by the redshifted composite quasar spectrum.
%
We choose very broad, uniform distributions, summarised in Table \ref{tab:binary params}, to cover all possibilities. 
The bounds on mass ratio and eccentricity are set based on the modelling capabilities of \texttt{binlite} and the simulations available from \cite{Siwek_2023}. 

Regarding the redshifted orbital period, we allow a maximum period of 10 years, corresponding to only one cycle within the 10-year LSST baseline, even though periodicity searches typically require 2-3 observed cycles. In addition, we divide the (observer frame) period range equally into 3 regimes, summarised in Figure \ref{fig:groups}:\\ (1) ``long period'' ($2\,\mathrm{yrs}$ to $10\,\mathrm{yrs}$) \\
(2) ``medium period'' ($0.5\,\mathrm{yr}$ to $2\,\mathrm{yrs}$)\\
(3) ``short period'' ($1\,\mathrm{day}$ to $0.5\,\mathrm{yr}$). \\
Periods within each group are drawn from a log-uniform distribution so that the three groups are equally represented in the total dataset. These regimes roughly correspond to three interesting possibilities in quasar periodicity investigations. The longer-period binaries are expected to be more common in the population, but are harder to detect \citep{Haiman_2009}. They are also more prone to false positives, since the periodicity does not repeat many times. Conversely, the short-period binaries are rare, but if present, they should be inherently easier to detect \citep{Lin_2026,Bertassi_2026b}.
Such binaries will be easier to confirm because many cycles will be completed within the LSST data. The intermediate regime may offer the highest discovery potential, as it represents a trade-off
between the number of expected binaries and the number of observable cycles to ensure reliable identification.
We similarly split each simulation group in total binary mass by mass dex to avoid bias and ensure we have adequate representation of all masses. The total masses are therefore uniformly distributed within each mass dex, although not uniform over the full range.

\begin{table}
    \centering
    \caption{Range of binary parameters used in our simulations and types of distributions from which they are drawn. \newline
    $^*$ The period is drawn from uniform distributions in three distinct regimes.}
    \begin{tabular}{c c c}
    \hline
    Parameter & Range & Distribution \\
    \hline
    \hline
    Total mass & $[10^5 M_{\odot}, \,10^{10} M_{\odot}] $ & uniform\\
    Mass ratio & [0.1, 1.0] & uniform\\
    Period & [1 day, 10 yr] & piecewise log-uniform$^*$\\
    Eccentricity & [0.0, 0.7] & uniform\\
    Inclination & $[-90^{\circ}, \, 90^{\circ}] $ & uniform in $\sin(i)$\\
    Arg. of pericentre & $[0^{\circ}, \, 360^{\circ}]$ & uniform\\
    Redshift & $[\sim 0, \, 7] $& uniform \\
    \hline
    \end{tabular}
    \label{tab:binary params}
\end{table}

\begin{figure}
    \centering
    \includegraphics[width=1.0\linewidth]{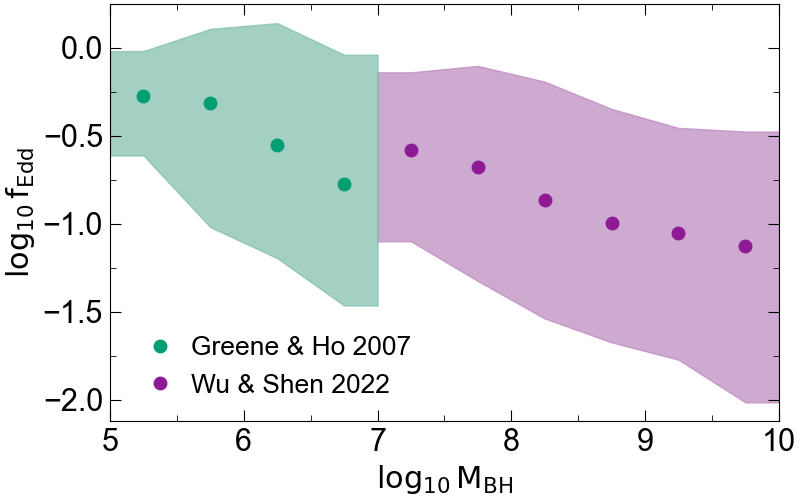}
    \caption{Eddington fraction distributions as a function of the quasar mass (here associated with the binary total mass), for low-mass and high-mass quasars from \protect\cite{GreeneHo_2007} and \protect\cite{WuShen_2022}, respectively. The markers show the mean Eddington fraction in each bin, spanning 0.5 dex in mass. The shaded area spans the 5$^{th}$ to 95$^{th}$ percentiles in each bin.}  
    \label{fig:fedd dist}
\end{figure}

The mean magnitude of each simulation depends on the Eddington ratio, $f_{\rm Edd}$, which, in turn, depends on the mass of the central SMBH, here associated with the total mass of the binary. For this, we use large samples of quasars from the Sloan Digital Sky Survey (SDSS) with estimated Eddington ratios and virial black hole masses. In particular, we use data from \cite{WuShen_2022} for high-mass binaries,  with $10^7 \leq M_{\rm tot} \leq 10^{10} \; \; M_{\odot}$, while for the low-mass end with $10^5 \leq M_{\rm tot} < 10^7 \; \; M_{\odot}$, which is sparsely covered by the former, we use \cite{GreeneHo_2007}.
We separate the datasets into bins of 0.5 dex in total mass, and we randomly draw a value of Eddington fraction from the corresponding mass bin. To avoid outliers, we draw from the distributions between the 5$^{th}$ and 95$^{th}$ percentiles in each bin, as shown in Figure \ref{fig:fedd dist}.

When drawing from the broad distributions, some sets of parameters will produce lightcurves that are too dim (with brightness below the single-epoch detection limit, \citealt{Bianco_2022}) or too bright (with brightness above the saturation limit of 16, \citealt{Ivezic_2019}). 
When generating each simulation, we check if the selected parameters produce a lightcurve visible to LSST in at least one of the $ugrizy$ bands. If the signal's average magnitude is dimmer than the limiting magnitude or brighter than saturation limit for all six bands (listed in Figure \ref{fig:photoerr scatter}), the parameters are flagged as unobservable. This allows us to determine which binary parameters can produce observable signals by LSST. 

We simulate four datasets, each consisting of 600,000 simulations, varying the source sky position to ensure a complete representation of the survey and drawing the binary parameters from broad distributions, as described above. Each simulation also includes quasar noise (two datasets with DRW and two with DHO variability), the parameters of which are given by Equations \ref{eq:drw params} and \ref{eq:dho params} based on the binary parameters. For each binary simulation, we also produce a noise-only lightcurve ``twin'' with the same parameters (but different noise realization). For the latter, we inject the noise at a mean magnitude determined from the average of 5 orbits of the respective binary signal for a given set of input parameters. This ensures that the photometric errors are comparable across pairs of lightcurves. Each pair of lightcurves also has the same observing pattern, as they are simulated for the same sky position.

The runtime of each simulation (producing a six-band lightcurve) varies between $\sim30$ seconds to $\sim6$ minutes.
The variation is primarily due to the simulated period and survey mode.  
For shorter period binaries, \texttt{binlite} must model more orbits to fill the 10 year baseline, so these simulations are more computationally expensive. Similarly, DDF lightcurves take longer to run due to the significantly higher number of observations and because we use an increased temporal resolution for  \texttt{EzTao} compared to the WFD simulations (see Section \ref{sect:rubinsim}). Lastly, when simulating 
low-mass binaries, many of the trial sets of parameters will produce lightcurves too dim for LSST and will be flagged as unobservable. Many attempts are thus required to find a set of parameters that produces an observable lightcurve, which increases the runtime for that part of the parameter space.

\section{Results} \label{sect:results}
We present the results from our simulations sets.
In Section \ref{sect:results binaries det by LSST}, we delineate the binary parameter space that can produce observable lightcurves in LSST.
In Section \ref{sect:results lc quality}, we examine the observational properties of the simulated lightcurves (cadence, photometric errors). Finally, we quantify the strength of the binary signals in Section \ref{sect:results signal and noise}.
Throughout this section, we show results for the \texttt{drw+p} dataset.

\begin{figure*}
    \centering
    \includegraphics[width=1.0\linewidth]{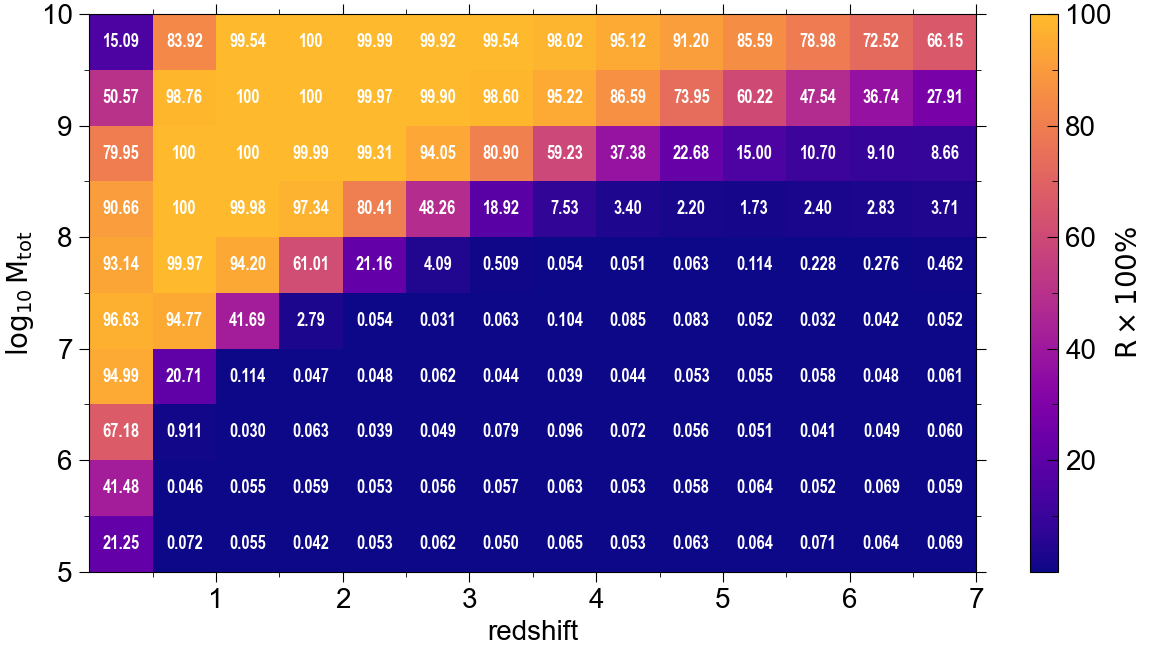}
    \caption{Observability rate in Equation \protect\ref{eq:obs rate} as a function of total mass and redshift.}  
    \label{fig:acceptance rate}
\end{figure*}

\subsection{Observability of binary lightcurves in LSST} \label{sect:results binaries det by LSST}

We simulate a variety of binary signals with parameters randomly drawn from broad distributions, as summarised in Section \ref{sect:simulated datasets}. Next, we examine which sets of parameters produce lightcurves that will be observable by LSST. 
We clarify that by observable, we mean whether a set of parameters will produce a signal with average magnitude between the single-visit detection limit and the saturation limit in at least one band. This does not account for whether or not the periodicity can be detected in the presence of quasar noise, as this analysis is beyond the scope of this paper. 

We quantify the observability as a function of the binary parameters by computing the rate, $R$, at which a certain set of parameters produces lightcurves with magnitudes brighter than the depth of LSST and dimmer than the saturation limit in at least one band:
\begin{equation}
    R=N_{\rm observable}/ \left(N_{\rm observable}+N_{\rm unobservable} \right)
    \label{eq:obs rate}
\end{equation}
where $N_{\rm observable}$ and $N_{\rm unobservable}$
are the number of simulations that produce lightcurves within and outside the LSST brightness range, respectively. The final datasets only include lightcurves from observable sets of parameters, but we record the unobservable parameters sets separately for reference (available upon request). The parameter distributions in the final datasets deviate from the distributions we draw from because certain regions of the parameter space are more likely or less likely to produce an observable signal. However, when combining the observable and unobservable sets of parameters, we recover the input distributions in Table \ref{tab:binary params}.

We find that the total binary mass and redshift are the main factors that affect the observability of the binary lightcurves. 
In Figure \ref{fig:acceptance rate}, we show the observability rate $R$ as a function of total mass and redshift\footnote{Each set of mass and redshift can produce a range of observable magnitudes, primarily due to the distribution of simulated Eddington ratios (see Figure \ref{fig:fedd dist}).} in a 2D histogram with mass bins of 0.5 dex and redshift bins of 0.5. 
We see that binaries with high total mass ($M_{\rm tot} \gtrsim 10^8 M_{\odot}$) and moderate redshifts ($0.5 \lesssim z \lesssim 3$) are expected to be easily observable, with observability rates close to 100\%. The observability decreases for lower-mass binaries ($M_{\rm tot}<10^7M_{\odot}$), with $<1\%$ of these simulations producing observable lightcurves beyond the relatively nearby universe. In addition, the rate decreases for higher redshifts, as expected, with only the highest masses ($M_{\rm tot} \gtrsim 10^9 M_{\odot}$) producing observable lightcurves at high rates at the highest examined redshifts ($z>5$). The low-mass and high-redshift quasars typically produce lightcurves too dim for LSST, which drives down the observability rate. There is also a small part of the parameter space, corresponding to high-mass, low-redshift binaries, that produce very bright signals. These signals are brighter than the LSST saturation limit and are also considered unobservable by our definition. Such sources should be rare, since most massive nearby AGN have low Eddington fractions.

We further emphasise that the observability rates cannot be translated into expectations for the observed population of binaries. According to the quasar luminosity function, low-mass quasars may be more abundant than high-mass ones \citep{Vestergaard_2009}. Therefore, despite being dimmer, they may still outnumber the brighter binaries that are easier to observe. Additionally, the observed population will likely be dominated by long-period binaries, which are expected to be more common than short-period binaries \citep{Haiman_2009,2026arXiv261033159B}, whereas here, we have assumed log-uniform distributions in three distinct period regimes. In a future study, we will produce similar simulations based on expectations for the underlying quasar and binary population (see also Section \ref{sect:discussion}). An alternative approach is to re-weight the current datasets based on the underlying population.

\begin{figure*}
    \centering
    \includegraphics[width=0.85\linewidth]{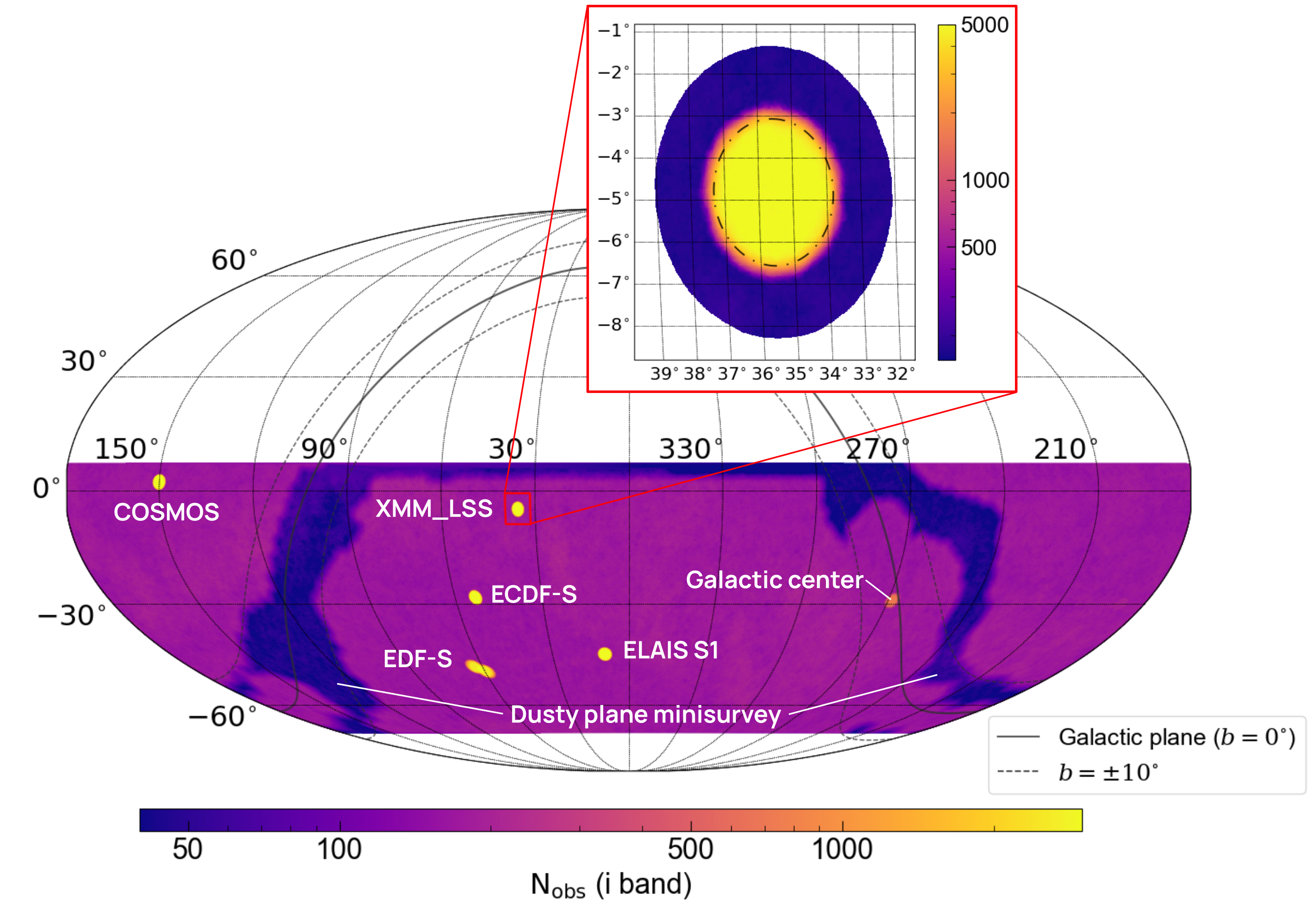}
    \caption{Total number of $i$ band observations after the 10 year LSST operation as a function of sky position. The black curves mark the Galactic plane, with the solid line delineating Galactic latitude $b=0^{\circ}$ and the dashed lines $b=\pm10^{\circ}$. The purple region corresponds to the WFD, which covers the majority of the footprint, and several mini-surveys, and the solid yellow spots show the DDFs. 
    The inset plot shows a zoom-in view of the \texttt{XMM\_LSS} DDF outlined in red, with a rescaled colourbar. The black dash-dotted line outlines the central $3.5^{\circ}$ of the DDF, which receives the highest number of observations.} 
    \label{fig:npts map}
\end{figure*}

\subsection{Properties of the simulated lightcurves} \label{sect:results lc quality}

The results presented below are based on the sets of parameters that produced observable lightcurves. The simulated datasets reflect our expectations for the entire LSST dataset in terms of observing mode, with $10\%$ of the simulated lightcurves in the DDFs and the remaining $90\%$ are in the WFD region (including mini-surveys).

In Figure \ref{fig:npts map}, we show the total number of observations $N_{\rm obs}$ in the $i$ band over the 10-year baseline, as a function of sky position. Overall, the coverage is fairly uniform across the sky, with the purple region that covers a majority of the LSST footprint corresponding primarily to the WFD. 
The dark blue region with a lower number of observations corresponds to the Dusty Plane mini-survey, i.e. the portion of the Galactic plane outside of the Galactic bulge. This is typically avoided in all-sky surveys due to the high stellar density and dust extinction, so AGN from this region will likely be heavily obscured (see Section \ref{sect:discussion}).
The orange spot with an increased number of observations is towards the Galactic centre. %
Mini-surveys, like the North Ecliptic Spur and South Celestial Pole, are also partially included (though they extend north and south of the simulated declination limits), but they do not have distinguishable features from their surroundings in the $i$ band. 

The bright yellow spots on the map represent the DDFs, which have significantly denser sampling. The inset plot shows a zoom-in view of the XMM-Newton Large-Scale Structure (XMM\_LSS) DDF. Note that we have used a rescaled colourbar to better visualise the higher number of observations in that region. As is clearly visible, the central region, delineated with the dash-dotted line in Figure \ref{fig:npts map} (with a diameter of $\sim3.5$ degrees, similar to the diameter of the LSST camera), will be more densely covered and is formally considered the DDF.
However, as mentioned in Section \ref{sect:rubinsim}, in the DDF simulations, we also consider the blue annulus surrounding this region, which receives increased visits compared to the WFD, although less than the central DDF region. This area of increased coverage is the result of the LSST camera pointing towards the DDFs with a different orientation from one visit to the next.

The general features in Figure \ref{fig:npts map} are present in all bands, but the filter rotation strategy is slightly different in each field, depending on the scientific goals and priorities. For instance, the low-dust WFD is most densely-sampled in the $rizy$ bands, the Galactic plane in $griz$, and the South Celestial Pole mini-survey in  $ugri$.

\begin{figure*}
    \centering
    \includegraphics[width=1.0\linewidth]{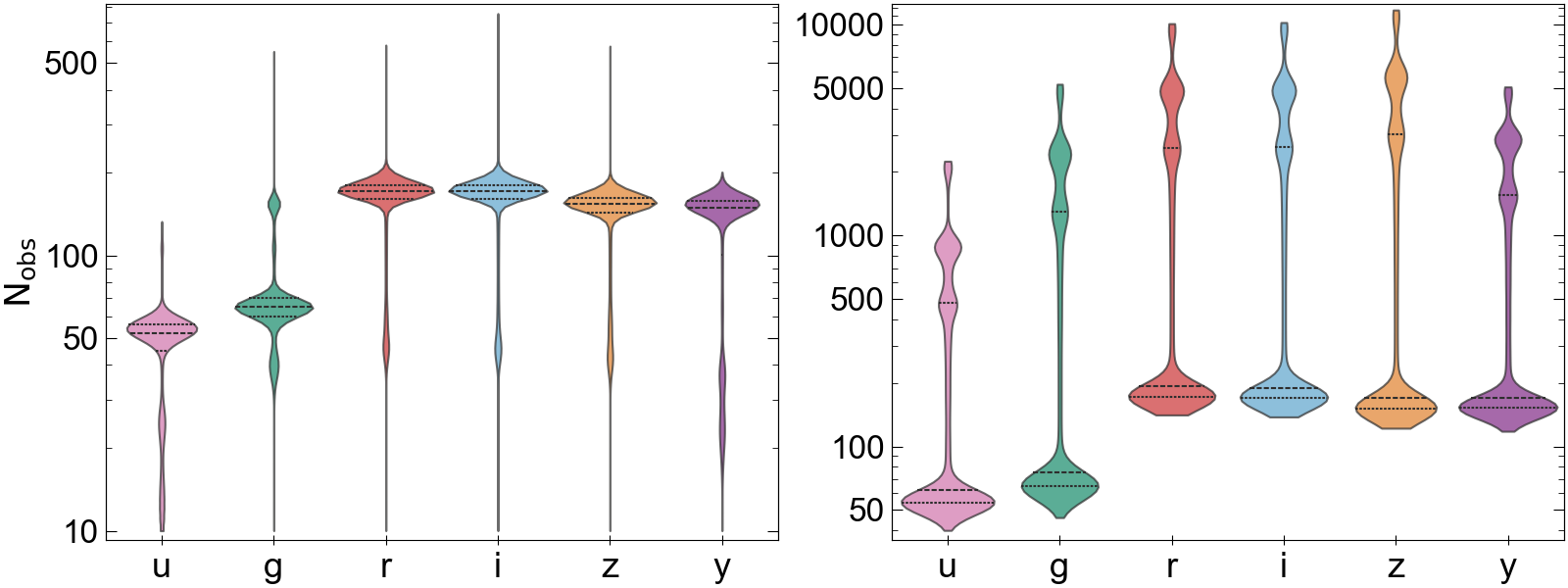}
    \caption{Total number of observations per lightcurve in the WFD (left) and DDFs (right). Dashed lines mark the median, and dotted lines the 25$^{th}$ and 75$^{th}$ percentiles of the distributions. Lightcurves with $N_{\rm obs}<10$ were excluded.}  
    \label{fig:npts violins}
\end{figure*}

\begin{figure*}
    \centering
    \includegraphics[width=1.0\linewidth]{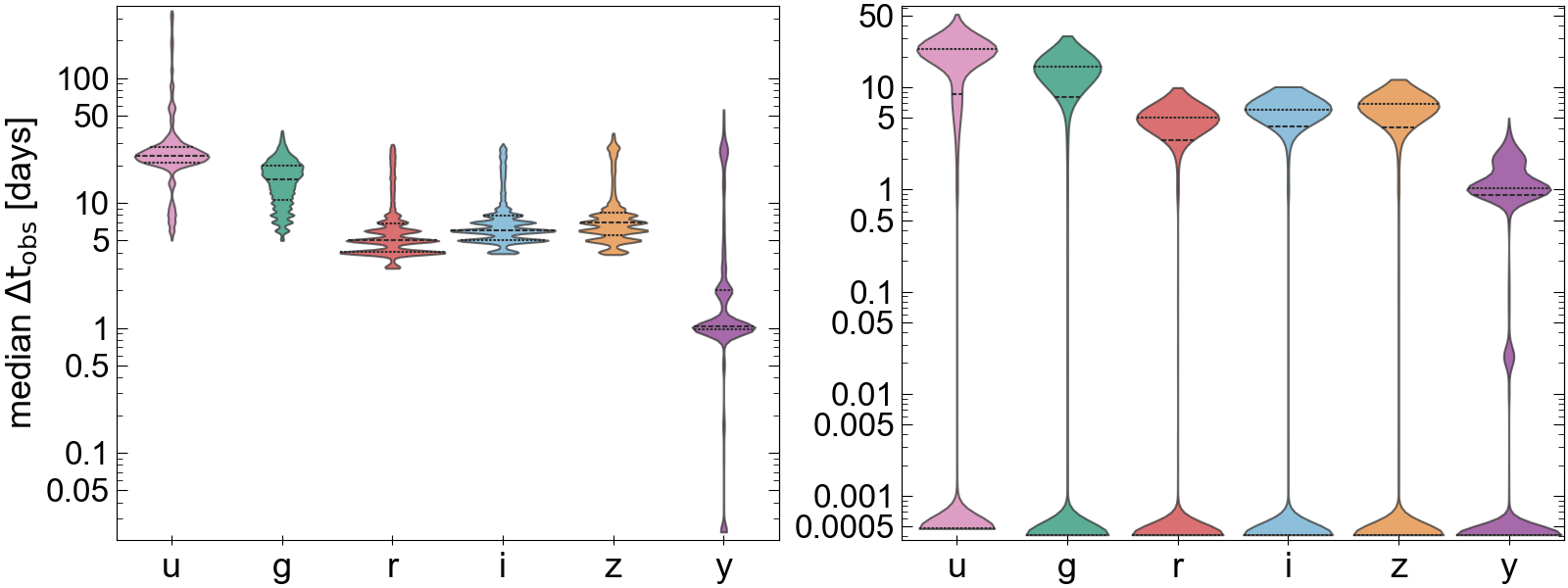}
    \caption{Effective cadence of lightcurves in the WFD (left) and DDFs (right). For WFD, we exclude outliers outside the 1$^{st}$ and 99$^{th}$ percentiles (in each band).
    Dashed lines mark the median, and dotted lines the 25$^{th}$ and 75$^{th}$ percentiles of the distributions.}  
    \label{fig:dt violins}
\end{figure*}

In Figure \ref{fig:npts violins}, we show the distribution of $N_{\rm obs}$ in each of the six bands, which summarises the band-to-band variations. The left panel shows the distributions of $N_{\rm obs}$ for the WFD, and the right panel for the DDFs. On each violin plot, the dashed line represents the median, and the dotted lines mark the $25^{th}$ and $75^{th}$ percentiles.
We exclude lightcurves from a small fraction (1.9\%) of simulations with $\leq$10 observations in at least one band. 
Such sparsely sampled lightcurves primarily come from the Dusty Plane and the North Ecliptic Spur regions.
The WFD lightcurves have a median number of 50-65 observations in the $ug$ bands and 150-170 in the $rizy$ bands, with the densest sampling in the $r$ and $i$ bands. 
Lightcurves from the Dusty Plane mini-survey have $N_{\rm obs}<100$ in each band, 
while lightcurves from the Galactic centre have $N_{\rm obs}>250$ in at least one band, corresponding to the low and high-end tails of these distributions. 
The DDFs are sampled with $\sim10$ times more observations than the WFD, with a median number of 800 observations in the $u$ band, 2200-2600 observations in the $gy$ bands, 4500 observations in the $ri$ bands, and 5200 observations in the $z$ band. The second (lower) mode of the distributions in Figure \ref{fig:npts violins}, with $N_{\rm obs} \lesssim 1000$, corresponds to the outer regions, which we considered part of the DDFs.

We also examine the effective cadence, $\Delta t_{\rm obs}$, of the lightcurves, defined as the median time elapsed between consecutive observations. This is expected to be an important factor for periodicity detection. In Figure \ref{fig:dt violins}, we show the distributions of $\Delta t_{\rm obs}$ for the WFD (left panel) and the DDFs (right panel).
The distributions for the $riz$ bands in the WFD exhibit distinct peaks separated by intervals of one day (e.g., at $\Delta t_{\rm obs} = 3,4,5$ days) since the same field can only be visited again at night time (roughly in increments of days). Sparser lightcurves with $\Delta t_{\rm obs} > 10$ days in every band come from the Dusty Plane mini-survey. 
The distributions for the DDFs are bimodal. One mode corresponds to sky positions near the inner $\sim 4^{\circ}$ (in diameter), with frequent repeat observations between 36-42 seconds.
Approximately $40\%$ of the DDF simulations have $\Delta t_{\rm obs}$ in this range for all 6 bands, while the remaining 60\% corresponds to sky positions in the outer rings (which we also consider part of the DDF simulations in this study) with higher $\Delta t_{\rm obs}$ ($\gtrsim 1$ day). These regions have similar cadence to the highest-end of coverage for WFD in $rizy$.

Among the six bands, the observing patterns in
$u$ and $y$ are somewhat distinct. The $y$ band is background-noise limited (due to bright atmospheric airglow; \citealt{High_2010}) and requires 
more exposures to achieve sufficient depth through co-addition. On the other hand, the $u$ band, with little background noise, is read-noise limited \citep{cadencereport_2021}.
In addition, since the LSST camera can only hold five of the six filters at once, $u$ and $y$ filters are swapped roughly halfway through the lunar cycle, optimizing for moonlight conditions. The $grizy$ filters are used on nights where the moon is more than 40\% illuminated, and the $ugriz$ filters are used otherwise \citep{cadencereport_2021}.\footnote{The $u$ ($y$) band is most (least) impacted by moonlight because Rayleigh scattering of the moonlight is inversely proportional to wavelength ($\propto 1/\lambda^4$).} The filter swap explains the peak of the $\Delta t_{\rm obs}$ distribution in the $u$ band and the high-$\Delta t_{\rm obs}$ tail in $y$ band, while the peak in the $y$ band's distribution is due to pairs of visits, which are separated by only $\sim33$ minutes.

\begin{figure}
    \centering
    \includegraphics[width=1.0\linewidth]{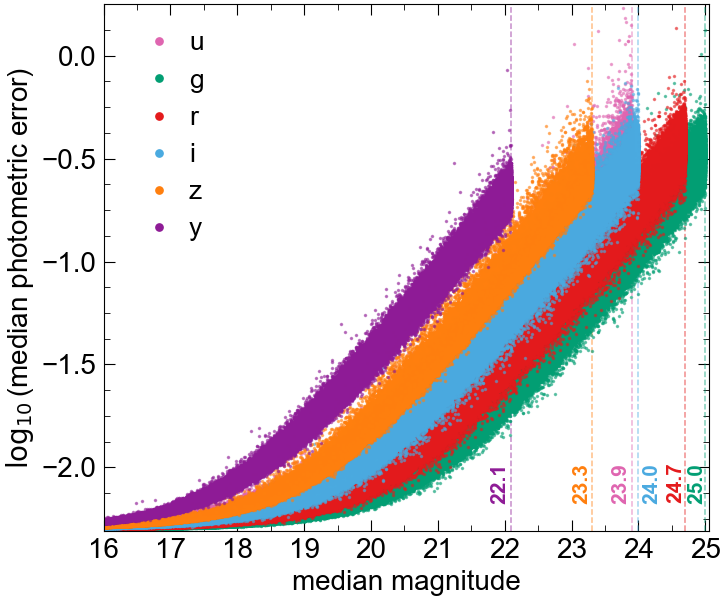}
    \caption{Median photometric error versus median magnitude of the simulated lightcurves. The vertical lines indicate the limiting magnitude in each band. 
    The $u$ band (which is not clearly visible in the figure) follows roughly the same distribution as the $i$ band.}  
    \label{fig:photoerr scatter}
\end{figure}

Finally, our ability to detect periodic signals is also affected by the photometric quality of the lightcurves. Each band has a different limiting magnitude, which determines the photometric errors. Figure \ref{fig:photoerr scatter} shows the median photometric error (i.e., the median $\sigma_1$ from Equation \ref{eq:photo err 1}) in each simulation as a function of the lightcurve's median magnitude. The random photometric error increases for dimmer sources, as in Equation \ref{eq:photo err 2}, while variations in the $5\sigma$ depth (e.g., for different sky positions and observation nights) produce the scatter in each band. The $g$ and $r$ bands have the smallest photometric errors, and the $z$ and $y$ bands have the largest. The limiting magnitudes for each band are shown with vertical lines in Figure \ref{fig:photoerr scatter}.

Overall, the $r$ and $i$ bands offer the best balance between effective cadence, sampling density, and photometric accuracy, and they may be the most promising for quasar periodicity detection. For the WFD, the $r$ band ($i$ band) has a median of 170 (171) observations and an effective cadence of 5 (6) days. For the DDFs, it has a median $\Delta t_{\rm obs}$ of 3 (4.1) days and 193 (189) observations, which, for both bands, increases to $\sim$4500 observations and a median $\Delta t_{\rm obs}$ of 35.94 seconds in the central regions. The $z$ and $g$ bands may be slightly worse than $r$ and $i$ for periodicity searches; the former has similar sampling pattern to $r$ and $i$ bands, but larger photometric errors, while the latter has smaller photometric errors, but is less densely sampled.

\subsection{Strength of the binary signals} \label{sect:results signal and noise}

\begin{figure}
    \centering
    \includegraphics[width=1.0\linewidth]{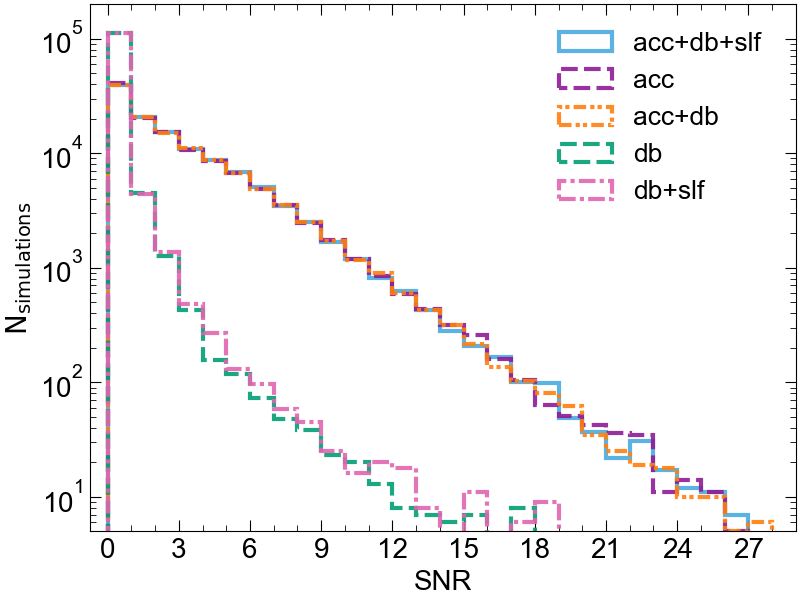}
    \caption{SNR distribution of the binary lightcurves with DRW variability, broken down by signal model: \texttt{acc+db+slf} (blue solid line), \texttt{acc} (purple dashed line), \texttt{acc+db} (orange dash-dot-dotted line), \texttt{db} (green dashed line), and \texttt{db+slf} (pink dash-dotted line).}
    \label{fig:snr hist}
\end{figure}

The properties discussed in Section \ref{sect:results lc quality} are determined by the LSST observing strategy, and will be similar for all LSST lightcurves (quasars, which we simulated here, but also stars, galaxies, etc.). Next, we focus on the properties of the injected binary signals and specifically how they compare with the simulated quasar variability. For this, we calculate a proxy for the signal-to-noise ratio (SNR), as
the ratio of the amplitude $A$ of the binary signal over the standard deviation of the quasar noise $\sigma_{\rm noise}$ (e.g., see \citealt{Witt_2022, Lin_2026}):
\begin{equation}
    \label{eq:snr}
   \rm SNR = \frac{A}{\sigma_{\rm noise}}
\end{equation}
The amplitude $A$ is calculated as the difference between the maximum and minimum of the periodic signal from the evenly-sampled idealised time series from \texttt{binlite}, while the noise amplitude $\sigma_{\rm noise}$ is the input $\sigma_{\rm DRW}$ and $\sigma_{\rm DHO}$ (for the DRW and DHO models, respectively), estimated from the binary parameters (SMBH mass, luminosity, and rest-frame wavelength). We emphasise that in this study, we use the SNR to estimate which binaries may have higher chances of being detectable, but we do not explicitly assess their detectability.
In a future study, we will use these simulations and different periodicity detection algorithms to carefully quantify which signals can be detected in LSST.

In Figure \ref{fig:snr hist}, we show the distribution of SNR in the $i$ band for the different types of periodic signals. We find that most simulations have relatively low SNR, with only 42.0\% of the lightcurves in this dataset (and 49.3\% in the \texttt{dho+p} dataset) having SNR$\,>1$. This is a significant finding and could explain why confidently detecting binaries in time-domain surveys has remained challenging; weak, low-SNR signals are easy to miss. For instance, the Bayesian model selection presented in \citet{Witt_2022} and tested with LSST-like lightcurves shows a true positive rate of almost 100\% for sinusoidal signals with SNR $\sim6$, but it reduces to <50\% for SNR $\sim2$. The Lomb-Scargle periodogram can recover $\sim50\%$ of the sinusoids and $\sim2\%$ of the sawtooth-shaped signals for SNR $\sim6$, but reduced respectively to $<20\%$ and $<1\%$ for SNR $\sim$2 \citep{Lin_2026}.\footnote{The definition of SNR in those studies was based on the half amplitude of the periodicity, but we have adjusted the numbers according to our definition for direct comparison.}

As is also obvious from Figure \ref{fig:snr hist}, the type of injected binary signal has a prominent effect. Lightcurves that include periodic accretion modulations (e.g., \texttt{acc+db+slf}, \texttt{acc+db}, and \texttt{acc}) tend to have higher SNR compared to those without (\texttt{db} and \texttt{db+slf}). The lightcurves with periodic accretion are overrepresented in the high SNR subset, accounting for almost 95\% of the SNR$\,>1$ simulations in the \texttt{drw+p} dataset, even though the accretion signal is present in only 60\% of each dataset (see Figure \ref{fig:groups}). This is because this type of signal often produces the largest amplitudes. Also, unlike the \texttt{db} and \texttt{db+slf} cases, the amplitude does not diminish for certain orientations of the binary orbit.

\begin{figure}
    \centering
    \includegraphics[width=1.0\linewidth]{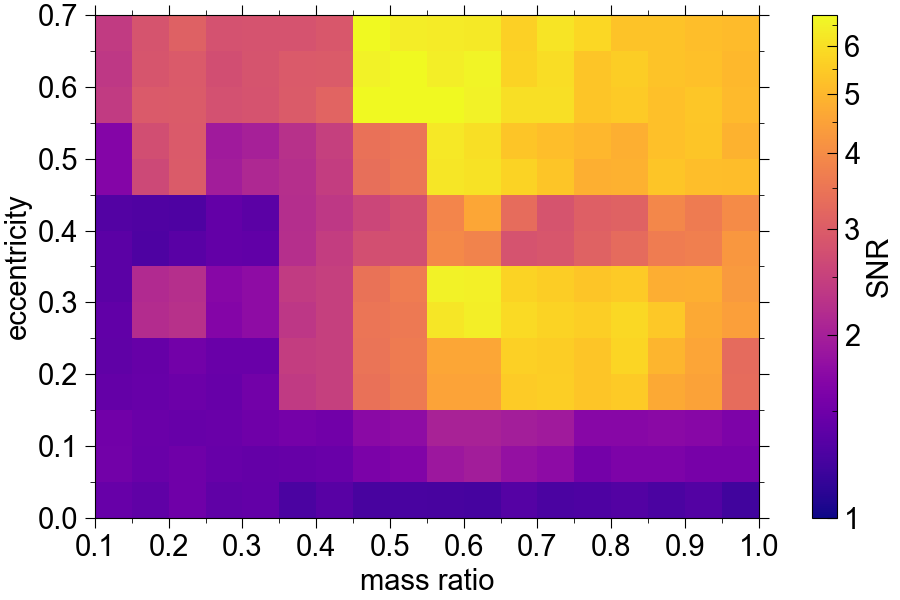}
    \caption{SNR distribution as a function of mass ratio and eccentricity for simulations with the accretion signal and $\mathrm{SNR}>1$.}
    \label{fig:snr qe grid}
\end{figure}

The high-SNR lightcurves likely represent the most promising cases for periodicity detection. Therefore, we next focus on the subset of lightcurves with SNR$>1$ and accretion modulation signals (\texttt{acc+db+slf}, \texttt{acc+db}, \texttt{acc}). 
We examine which binary parameters produce the higher-SNR signals and find that most parameters follow the same the distributions as the underlying simulations. However, we see a preference for high mass ratios ($q \gtrsim0.45$) and moderate-to-high eccentricities ($e \gtrsim 0.15$). This is likely driven by the increased amplitude of the accretion signal, consistent with expectations for the forced precession regime identified in \cite{Siwek_2023}.
In Figure \ref{fig:snr qe grid}, we demonstrate this by showing the median SNR as a function of mass ratio and eccentricity.
Another important trend we observe in this high-SNR subset is an under-representation of short-period binaries ($P<0.5$ years), because the amplitude of the accretion modulation signal increases with the period. This can also have important implications for periodicity searches because short-period binaries, albeit rare, are expected to be easier to identify \citep{Witt_2022, Lin_2026, Bertassi_2026b}; however, that may not be possible if they produce weak signals.

Next, we examine the smaller subset of signals without accretion modulation (\texttt{db} and \texttt{db+slf}) and SNR$>$1. We observe different trends in this subset with a preference for high mass binaries with short periods, likely because these systems achieve highly relativistic velocities, resulting in higher signal amplitudes. The orbital inclination is also an important factor for this type of signals, since binaries with edge-on orbits have higher amplitudes and thus higher SNR.

The SNR is a useful metric, and the above findings can guide our expectations for binary discoveries in LSST.
However, it is worth recognizing some limitations. First, the SNR alone cannot fully predict periodicity-detection efficiency. The detectability is also affected by the periodicity search method, the signal type and its period \citep{Witt_2022, Davis_2024, Lin_2026, Bertassi_2026}, and the lightcurve quality (see below). 
In addition, our simulations provide realistic binary signals, and realistic quasar noise, with properties associated with the binary properties. Extending known correlations for the typical quasars (which are likely single-SMBH) to the binary case is a reasonable assumption, but its validity is uncertain. Moreover, the binary parameters were drawn from broad distributions, but a future study should examine how the SNR distribution changes when a more realistic binary population is considered (see discussion in Section \ref{sect:discussion}).

\begin{figure}
    \centering
    \includegraphics[width=1.0\linewidth]{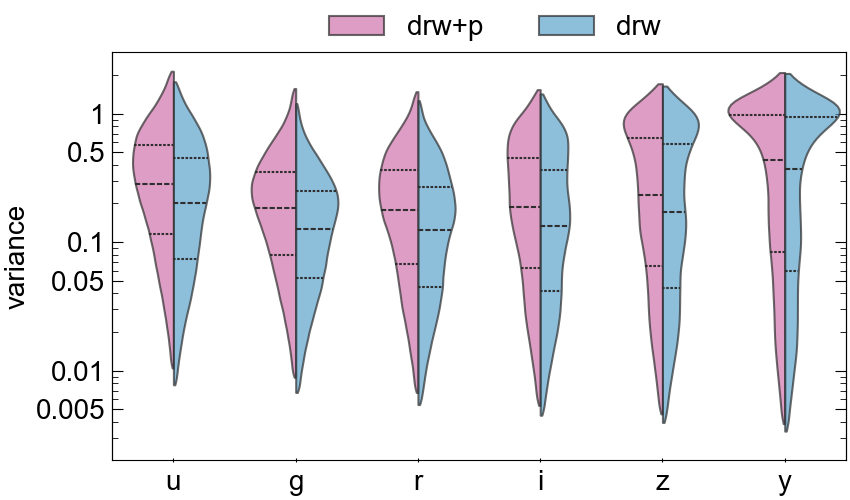}
    \caption{Distribution of lightcurve variances in each LSST band, for the \texttt{drw+p} (pink) and \texttt{drw} (blue) datasets. Values outside the 1$^{st}$ and 99$^{th}$ percentiles are excluded from the plot. The dashed lines represent the 50$^{th}$ percentile in each distribution, and the dotted lines mark the 25$^{th}$ and 75$^{th}$ percentiles.}  
    \label{fig:variance violins}
\end{figure}

Finally, the SNR in Equation \ref{eq:snr} is calculated theoretically from evenly sampled  time series from \texttt{binlite} and only in the $i$ band above. However, the signal, the noise, and the LSST data quality (cadence, photometric errors, etc.) vary from band to band and can affect our ability to detect periodicity. We quantify the combined effects of these factors by calculating the variance of the simulated lightcurves for the \texttt{drw+p} and \texttt{drw} datasets in all six bands, which we show in Figure \ref{fig:variance violins}. Each violin plot shows the 1$^{st}$-99$^{th}$ percentiles of the distributions of the variance. These distributions show median increases from the \texttt{drw} to the \texttt{drw+p} dataset by 40.1\%, 45.8\%, 42.6\%, 40.0\%, 37.5\%, 17.0\%  in the $ugrizy$ bands, respectively.
Therefore, the lightcurves with the periodic binary signals have overall larger variances compared to their noise-only counterparts, as expected.  
However, even though binaries are more variable than the single-SMBH quasars, using the lightcurve variance to pre-select candidates may be very ineffective, given the significant overlap in the values of the two populations. 
The difference in variances is more significant for the bluer bands, where the photometric errors are smaller. This means that, with the exception of $y$ band where the photometric errors are larger, the LSST photometric errors do not wash out the binary signal.

\section{Discussion} \label{sect:discussion}
In this study, we simulated LSST-like lightcurves with a variety of binary signals injected on top of quasar variability. We generated six-band lightcurves with properties (baseline, cadence, photometric errors) as expected for LSST. We have also made several simplifying assumptions. Here we discuss how these choices impact our results and potential future improvements.

\textbf{Binary Signals}: The binary signals were simulated using the public software \texttt{binlite} \citep{binlite_code}, which provides the accretion modulation signal and the aggregated relativistic Doppler boosting and self-lensing signal for equal-mass binaries and a variety of eccentricities. The Doppler boost and self-lensing signals can be estimated analytically, while the periodicity due to accretion modulations is obtained from numerical simulations at each set of binary parameters $q$ and $e$. 
The original \texttt{binlite} contains data from simulations spanning a continuous range in eccentricities below $0.8$ ($0.7$) for prograde (retrograde) discs at $q=1$.
We expanded \texttt{binlite} to include unequal mass binaries using simulations from \cite{Siwek_2023}. However, the accretion templates for unequal-mass binaries from \citet{Siwek_2023} are available only for fixed pairs of mass ratio and eccentricity . Hence, when we randomly draw input parameters, we obtain the periodic template from the nearest pair. A recently developed tool, \texttt{calypso} \citep{Siwek_2026}, uses machine learning to interpolate the time series from \cite{Siwek_2023} 
and provides the accretion rate at any $q$ and $e$. Future simulations could incorporate this to capture a wider variety of potential signals.

Moreover, the accretion templates employed in this work are obtained from 2D hydrodynamical simulations, which assume locally isothermal discs, and are then converted into fluxes assuming blackbody emission.
We have also only focused on prograde binary accretion signals (even though \texttt{binlite} can accommodate retrograde configurations), as the unequal-mass accretion rates from \citet{Siwek_2023} cannot be generalised to the retrograde case.
There are several simulations of CBDs with similar height-integrated isothermal viscous hydrodynamics for a range of binary and disc parameters. These could also be integrated into \texttt{binlite} to expand the mass ratio, eccentricity, disc thickness, and viscosity coverage of the parameter space for different numerical choices and codes \citep[e.g.,][]{Tiede2020, Ragusa2020, Duffell+2020, Zrake_2021, Dittmann2022, Dittmann_2023, ONeill_2025, Dittmann_2026}.
Moreover, there are simulations that include more relevant physics for smaller ranges of the parameter space, including 3D simulations \citep[e.g.][]{Moody_2019, Franchini_2022}, with cooling prescriptions \citep{Farris_2015, WesternacherSchneider_2020, Tiede_2026, ONeill_2026}, magnetic fields \citep{Noble_2009, Shi+2012, Most_2025}, radiation \citep{Tiwari_2025, Chan_2025}, and general relativity \citep{Farris_2011, Farris_2012, RITgroup_2025}. All have varying levels of approximation and different combinations of the above physics. 
As the community develops towards full physics calculations spanning a wider part of the parameter space, we plan to compare our results to these simulations. 
The post-processing of the simulation outputs in \texttt{binlite} could be further improved with, e.g, inclusion of irradiation or more complex cooling mechanisms, such as are expected from coronae or radiatively inefficient accretion flows \citep[e.g.,][]{BADAF:2025}.
These additions can provide a wider variety of periodic templates, which may be key in training periodicity detection algorithms to detect binary systems.

Moreover, the simulations from \cite{Siwek_2023} show significant variability over time, with the periodic template evolving over many orbits. We have not included this effect since this is not consistent with the template generation in \texttt{binlite}, which assumes strictly periodic profiles, and such evolution would occur on long, $\mathcal{O}(100)$ orbit timescales.
We instead isolate the repeating shape of the accretion modulation from one (or five) orbit(s) to use as the template. 
We have also not included the possibility that the disc forces may cause eccentric binaries to precess, which can alter line-of-sight modulations like the Doppler boosting and self-lensing signals \citep{Tiede_2024precession,DeLaurentiis2025, Garg_2026}; however, \citet{Tiede_2024precession} demonstrated that this effect is most significant for relatively low-mass binaries with $M_{\rm tot} \lesssim 10^7 M_{\odot}$.
In addition, the orbital period of the binary may evolve due to the emission of GWs, whereas here, we have injected binary signals with constant periods over the 10 year LSST baseline. This effect can be important for binaries with short periods since observing the characteristic chirping behavior in LSST lightcurves can be a very convincing binary signature \citep{Xin_2026}.
If binary signals are indeed not strictly periodic (e.g., due to orbital evolution or because their periodic shape changes over time), finding such signals will be challenging. 
Therefore, it is crucial to expand our simulations with signals that show such variability and subsequently train and test periodicity detection algorithms on those.

Finally, we have simulated a broad range of binary parameters without imposing any cuts. For a subset of parameter combinations, the binary separation can become so small (smaller than the sum of their respective Schwarzschild radii) that the SMBHs should have merged. This is relevant only for a small part of the parameter space, primarily high-mass binaries with very short periods. For instance, for an equal-mass binary with a total mass of $10^8M_{\odot}$ at redshift $z=3$, this would correspond to an observed period of less than a day. When the two SMBHs reach small separations, the tidal truncation of the minidiscs is an additional effect that arises in \texttt{binlite}. 
This can impact a wider part of the parameter space, but it will only affect the predicted signals for Doppler boosting and self-lensing.

\textbf{Binary Populations}: The lightcurves we simulated cover a broad range of binary parameters, randomly drawn from uniform distributions (see e.g., Table \ref{tab:binary params}). This is because one of our goals is to provide datasets in which all parameters are equally represented. Given the large number of simulations, this choice gives the user the possibility of downsampling the dataset according to any selection function they choose, since a realistic binary population is likely derived from more complex distributions of parameters. For instance, due to binary evolution, we expect long-period binaries to be more common and more likely to be detected than short-period ones \citep{Haiman_2009, Bertassi_2026b}, while in our datasets, we have included three distinct period regimes, with the period drawn from log-uniform distributions. Similarly, the quasar population peaks at redshift $\sim$2 \citep{Richards_2006, Shen_2020}, while we have simulated a uniform distribution from 0 to 7. Additionally, we assumed a uniform distribution for binary total mass. However, it is likely that binaries may follow the quasar mass function, in which low mass quasars are more common compared to high mass (albeit less bright; \citealt{Vestergaard_2009}) and their relative abundance may evolve with redshift. In a future study, we plan to simulate binary lightcurves starting from a realistic underlying population of binaries (see also \citealt{Bertassi_2026b}). 


\textbf{Quasar Variability}: Our simulations include two different types of quasar variability. First, we simulate DRW variability, which is the most widely used model for quasar lightcurves in the optical band \citep[e.g.,][]{Kozlowski_2010, MacLeod_2010, Suberlak_2021,Burke_2023}. 
However, recent studies have revealed deviations from this model \citep[e.g.,][]{Mushotzky_2011, Kasliwal_2015, Smith_2018, Stone_2022, Arevalo_2024} and the DHO model has been proposed as an extension \citep[e.g.,][]{Kasliwal_2017, Moreno_2019, eztao_paper}.
As a higher-order CARMA model, the DHO model allows for more flexibility and provides a better fit to optical quasar lightcurves.

DHO processes can be classified into two regimes, namely the overdamped and underdamped DHO, but the majority of quasar lightcurves are better described by an overdamped model. For the latter, \citet{eztao_paper} identified correlations between the quasar properties and the DHO parameters, similar to the DRW case. 
On the other hand, robustly quantifying the DHO parameters for the underdamped case requires longer baselines and higher photometric accuracy compared to what was available in previous studies \citep{eztao_paper, new_eztao_paper}, and thus, correlations between the underdamped DHO parameters and the quasar properties are not yet available. Because of this, we have only simulated DHO noise in the overdamped regime; however, even if the underdamped DHO model is relevant for a small subset of quasars, it can fit features resembling quasi-periodic oscillations \citep{Tripathi_2026a, Tripathi_2026b}.
These are very important for quasar periodicity searches (e.g., they may introduce false detections in periodicity searches), and it is therefore important that this type of quasar variability is included in a future study.

Another possible limitation regarding our noise simulations is related to our choice to associate the DRW and DHO parameters with the binary properties by extending known correlations for the bulk population of quasars (which is likely dominated by single SMBH quasars). This is a reasonable assumption, but it is uncertain whether quasars associated with single SMBHs versus with binaries would have distinct noise properties.

Furthermore, our noise simulations do not include inter-band time lags that can arise due to emission from distinct regions in the accretion flow
\citep{Jiang2017}. A recently released version of \texttt{EzTao}, named \texttt{EzTaoX} \citep{eztaoX_paper}, provides the capability to model multi-band CARMA processes, including the continuum time lags. We plan to include this effect in a future study. We expect this effect to be minimal for periodicity searches in the medium- and long-period regimes. This effect may become important on the very short end of the period distribution, when the lags (typically a few days) are comparable to the periods. 

Lastly, the DRW and DHO are empirical models, which successfully describe the observed AGN variability. A self-consistent theory for the stochastic variability of quasars is not currently available. Recently, \cite{Secunda_2026} performed 3D magnetohydrodynamic (MHD) simulations of AGN accretion discs, which produce features consistent with AGN observations. Such simulations should be incorporated in future studies, since they provide more realistic templates for quasar variability than the CARMA models. This model also predicts flares that may resemble the binary self-lensing flares.

\textbf{Host Contamination and Dust Extinction}:
Our simulations do not include any flux contributions from the host galaxy. 
The \texttt{binlite} signal includes only the CBD and the two minidiscs, and thus the amplitude of the periodic signal is set relative to the accretion flux alone. In reality, the photometric aperture of LSST will measure an approximately constant flux from the host. This can dilute the fractional variability and weaken the periodic signal, particularly for low-redshift or low-luminosity AGN, where the host galaxy contribution may be dominant. \cite{Davis_2026} examined this effect directly for SMBH binary searches in LSST and found that host-galaxy contamination increases the false-positive rate and limits the detectability of genuine binary signals. This strongly affects low-mass, low-luminosity systems, which, as we demonstrated in Figure \ref{fig:acceptance rate}, are overall harder to observe with LSST.
Therefore, binaries from this region of the parameter space, even when they are bright enough to produce an observable lightcurve in LSST, may still produce a signal too diluted by its host galaxy to be detectable.

Additionally, we have not included dust extinction from the intergalactic and interstellar medium. This would make sources dimmer than the magnitudes we calculate. This effect is more significant through the Galactic plane due to the high level of dust extinction. However, it is unlikely that we will observe a large number of AGN in these areas, and most likely, such quasars will be excluded from periodicity searches due to the limited photometric quality.

\textbf{LSST Observing Strategy}: To simulate the survey properties, we use \texttt{rubin\_sim} with \texttt{baseline\_v4.3}. This is one of the standard baselines employed in simulations. However, the observing strategy has evolved in recent months, taking into account the on-sky performance of the telescope. The most up-to-date baseline includes a 10\% reduction in the number of visits to each sky position due to increased engineering and maintenance downtime. 
According to the current observing plan, the telescope will capture a single 30-second exposure instead of the previously planned two 15-second exposures, but this change is unlikely to impact quasar periodicity searches.
In addition, the DDF coverage will be split into ``shallow'' and ``deep'' seasons, achieving different single-night depths than previously expected.
Finally, the start date of LSST in \texttt{baseline\_v4.3} is set to November 2025, $\sim$9 months before the actual start of survey operations in June 2026. This is completely inconsequential for our simulations and subsequent tests for periodicity detection.

 \section{Conclusion}
\label{sect:conclusion}
In this work, we present simulated SMBH binary lightcurves with realistic quasar noise and observing properties, as expected for LSST. We also provide a control sample of lightcurves with quasar variability-only, using the same DRW (or DHO) parameters, mean magnitudes, and LSST observing pattern as in the binary datasets.
Specifically, we produce four datasets: two with injected binary signals (datasets \texttt{drw+p} and \texttt{dho+p}) and two with only quasar noise (datasets \texttt{drw} and \texttt{dho}).

We simulate binary signals using the public software \texttt{binlite}, which we extend to include unequal-mass ($q<1$) binaries using the hydrodynamic simulations in \cite{Siwek_2023}.
The injected binary signals include periodicity from accretion modulation, Doppler boosting, and self-lensing flares, as well as combinations of these three models. 
We generate lightcurves for a wide variety of binary parameters (total mass, mass ratio, observed period, eccentricity, inclination, argument of pericentre, and redshift), drawing from broad, uniform distributions. 
We split the simulations among three regimes of observed periods: ``long'' ($2\,\mathrm{yrs}$ to $10\,\mathrm{yrs}$), ``medium'' ($0.5\,\mathrm{yr}$ to $2\,\mathrm{yrs}$), and ``short'' ($1\,\mathrm{day}$ to $0.5\,\mathrm{yr}$).

The periodic signals are injected on top of realistic quasar variability, which we simulate using the public software \texttt{EzTao}. We simulate datasets with 
DRW and DHO variability models. We use known correlations between the DRW and DHO parameters and the quasar properties (SMBH mass, luminosity, redshift), which we associate to the binary properties (e.g., total binary mass). 
We use \texttt{rubin\_sim} to simulate realistic observing patterns and photometric errors for all six bands of LSST. Our simulations are representative of the entire LSST dataset, since we simulate lightcurves across the LSST footprint, with 90\% having properties characteristic of the WFD and 10\% of the DDFs. 

We quantify which binary parameters are more likely to produce observable lightcurves in LSST using the observability rate in Equation \ref{eq:obs rate}. We also characterise the observational properties of the simulated lightcurves (total number of observations, cadence, photometric quality, etc.) across all six LSST bands. Next, we estimate the SNR of the binary lightcurves using Equation \ref{eq:snr}, which compares the amplitude of the periodic signal to the standard deviation of the quasar noise. Lastly, we quantify the expected variability of the lightcurves by comparing the variance of the lightcurves with periodic signals versus the ones with stochastic variability-only. Our results are summarised below:
    
\begin{itemize}
    \item The brightness and thus the observability of binary and single-SMBH quasars is primarily determined by the total mass and redshift of the system.
    \item High-mass systems ($M_{\rm tot} \gtrsim 10^9 M_{\odot}$) produce observable lightcurves, even at high redshifts. 
    \item Low-mass quasars and binaries ($M_{\rm tot} \lesssim 10^7 M_{\odot}$) produce lightcurves below the sensitivity limits of LSST and are less likely be observable beyond the local universe ($z \lesssim 0.5$).
    \item High-mass, low-redshift sources produce lightcurves brighter than the saturation limit of LSST. 
    
    \item LSST provides very homogeneous coverage of the sky, with the exception of a few specific regions (e.g., targeted by mini-surveys).
    \item The lightcurves have similar properties across bands, with only the $u$ and $y$ bands showing somewhat distinct observing patterns.
    \item For quasar periodicity searches, lightcurves in the $r$ and $i$ band provide the best quality, closely followed by the $z$ and $g$ bands.
    
    \item Binaries typically produce relatively weak signals, compared to quasar variability, with only 42.0\% (in \texttt{drw+p}) and 49.3\% (in \texttt{dho+p}) having SNR$\,>1$. 
    \item Signals with periodic accretion tend to produce higher SNR, especially for binaries of high eccentricity and mass ratio.
    
    \item The binary lightcurves are typically more variable than the single-SMBH quasars (i.e., the DRW/DHO simulations), with variances higher by $\sim$35-45\% in $ugriz$ bands and by $\sim$15\% in $y$, due to its lower photometric quality. 

    \item The lightcurve variance may be ineffective in selecting binary candidates from single-SMBH quasars, as the two populations overlap significantly.

\end{itemize}
We make our simulated datasets publicly available, along with the code used to run our simulations and the modified \texttt{binlite} code. The accompanying release of \texttt{binlite} adds support for prograde binaries with mass ratios $0.1\le q\le1$ and enables the five combinations of accretion modulation, Doppler boosting, and self-lensing that are simulated in this work. 
This large suite of simulations can provide a benchmark to test quasar variability and quasar periodicity
detection algorithms. It also guides our expectations about the parameter space that could be observable by LSST.

\section*{Acknowledgments}
\textit{Funding}: ED was supported by a fellowship through the Washington NASA Space Grant Consortium and by funding from the WSU Office of Research through the New Faculty Seed Grant.
MC and MD are funded by the European Union (ERC-StG-2023, MMMonsters, 101117624).
This research used resources of the Center for Institutional Research Computing at Washington
State University.
ABK, DI, LCP, and SS acknowledge funding provided by the University of Belgrade - Faculty of Mathematics (451-03-33/2026-03/200104), Astronomical Observatory Belgrade (451-03-33/2026-03/200002) and the Faculty of Science of the University of Kragujevac (451-03-33/2026-03/200122) through grants by the Ministry of Science, Technological Development and Innovation of the Republic of Serbia. 
CR acknowledges support from SNSF Consolidator grant F01-13252 and ANID BASAL project FB210003. 
FR acknowledges support from ELSA Euclid Legacy Science Advanced analysis tools (Grant Agreement no. 101135203) funded by the European Union.
LHG acknowledges financial support from ANID program FONDECYT Iniciaci\'on 11241477.
\newline
\textit{Software}: \texttt{binlite} \citep{binlite_code}; \texttt{EzTao} \citep{eztao_code}; \texttt{rubin\_sim} \citep{rubinsim_code}; MATPLOTLIB \citep{matplotlib}; PANDAS \citep{pandas}; NUMPY \citep{numpy}; SCIPY \citep{scipy}; ASTROPY \citep{astropy}
\newline

\section*{Data Availability}

The datasets and the codes used to simulate them are available from \cite{dataset_zenodo}.



\bibliographystyle{mnras}
\bibliography{references} 


\section*{Affiliations}
\noindent
{\it
$^{1}$Department of Physics and Astronomy, Washington State University, Pullman, Washington, USA\\
$^{2}$Institute of Astrophysics, FORTH, GR-71110,
Heraklion, Greece\\
$^{3}$Space Telescope Science Institute, 3700 San Martin Drive, Baltimore, MD 21218, USA\\
$^{4}$Department of Physics and Astronomy, Johns Hopkins University, 3400 North Charles Street, Baltimore, MD 21218, USA\\
$^{5}$Niels Bohr International Academy, Niels Bohr Institute, Blegdamsvej 17, 2100 Copenhagen, Denmark\\
$^{6}$National Radio Astronomy Observatory, 520 Edgemont Road, Charlottesville, VA 22903, USA\\
$^{7}$Department of Astronomy, University of Virginia, 530 McCormick Road, Charlottesville, VA 22903, USA\\
$^{8}$Department of Physics \& Astronomy, Bishop’s University, 2600 rue College, Sherbrooke, QC, J1M 1Z7, Canada\\
$^{9}$Department of Astronomy and Astrophysics,  Pennsylvania State University, University Park, PA 16802, USA\\
$^{10}$Department of Physics \& Astronomy, Vanderbilt University, 2301 Vanderbilt Place, Nashville, TN 37235, USA\\
$^{11}$Department of Life \& Physical Sciences, Fisk University, 1000 17th Avenue N, Nashville, TN 37208, USA\\
$^{12}$Department of Astronomy, Faculty of Mathematics, University of Belgrade, Studentski trg 16, 11000 Belgrade, Serbia\\
$^{13}$Hamburger Sternwarte,Universit\"{a}t Hamburg, Gojenbergsweg 112, D-21029 Hamburg, Germany\\
$^{14}$Faculty of Science, University of Kragujevac, Radoja Domanovi\'ca 12, 34000 Kragujevac, Serbia\\
$^{15}$INAF - Osservatorio Astronomico di Brera, via Brera 20, I-20121 Milano, Italy\\
$^{16}$INFN, Sezione di Milano-Bicocca, Piazza della Scienza 3, I-20126 Milano, Italy\\
$^{17}$Università degli Studi di Milano-Bicocca, Piazza della Scienza 3, 20126 Milano, Italy\\
$^{18}$Department of Physics, 196A Auditorium Road, Unit 3046, University of Connecticut, Storrs, CT 06269, USA\\
$^{19}$Ru{\dj}er Bošković Institute, Bijenička cesta 54, 10000 Zagreb, Croatia\\
$^{20}$Department of Physics “Ettore Pancini”, University of Naples Federico II, Via Cintia 80126, Naples, Italy\\
$^{21}$INAF - Osservatorio Astronomico di Capodimonte, Via Moiariello 16, 80131 Naples, Italy\\
$^{22}$Centre for Astrophysics and Supercomputing, Swinburne University of Technology, Hawthorn, VIC 3122, Australia\\
$^{23}$Instituto de Estudios Astrof\'isicos, Facultad de Ingenier\'ia y Ciencias, Universidad Diego Portales, Av. Ej\'ercito Libertador 441, Santiago, Chile\\
$^{24}$Centro Interdisciplinario de Data Science, Facultad de Ingenier\'ia y Ciencias, Universidad Diego Portales, Av. Ej\'ercito Libertador 441, Santiago, Chile\\
$^{25}$Department of Astronomy, University of Michigan, 1085 South University Avenue, Ann Arbor, MI 48109, USA\\
$^{26}$Department of Physics and Astronomy, Wayne State University, 666W. Hancock St, Detroit, MI48201, USA\\
$^{27}$International Gemini Observatory/NSF NOIRLab, Casilla 603, La Serena, Chile\\
$^{28}$Department of Astronomy, University of Geneva, ch. d'Ecogia 16, 1290, Versoix, Switzerland\\
$^{29}$Instituto de Estudios Astrof\'{\i}sicos, Facultad de Ingenier\'{\i}a y Ciencias, Universidad Diego Portales, Avenida Ej\'ercito Libertador 441, Santiago, Chile\\
$^{30}$Kavli Institute for Astronomy and Astrophysics, Peking University, Beijing 100871, China\\
$^{31}$Como Lake centre for AstroPhysics (CLAP), DiSAT, Università dell’Insubria, Via Valleggio 11, 22100 Como, Italy\\
$^{32}$Columbia University, Pupin Hall, 538 W 120th St, New York, NY 10027, USA\\
$^{33}$New York University, Center for Cosmology and Particle Physics, 726 Broadway, New York, NY 10003, USA\\
$^{34}$Università di Trento, Via Sommarive 14, I-38123 Trento, Italy\\
$^{35}$Center for Computational Astrophysics, Flatiron Institute, New York, NY 10010, USA\\
$^{36}$Physics Department, Tor Vergata University of Rome, Via della Ricerca Scientifica 1, 00133 Rome, Italy\\
$^{37}$INAF - Astronomical Observatory of Rome, Via Frascati 33, 00040 Monte Porzio Catone, Italy\\
$^{38}$INFN - Rome Tor Vergata, Via della Ricerca Scientifica 1, 00133 Rome, Italy
}

\bsp	
\label{lastpage}
\end{document}